\documentclass[11pt,a4paper]{article}
\usepackage[a4paper,margin=25mm]{geometry}
\usepackage{times}
\usepackage{soul}
\usepackage{url}
\usepackage[hidelinks]{hyperref}
\usepackage[utf8]{inputenc}
\usepackage[small]{caption}
\usepackage{graphicx}
\graphicspath{{figures/}}   
\usepackage{amsmath}
\usepackage{amsthm}
\usepackage{amssymb}
\usepackage{booktabs}
\usepackage{algorithm}
\usepackage{algorithmic}
\usepackage{xcolor}
\usepackage{pgfplots}
\pgfplotsset{compat=1.17}
\usetikzlibrary{arrows.meta,decorations.pathreplacing}
\definecolor{cATP}{HTML}{1f77b4}
\definecolor{cLat}{HTML}{d62728}
\definecolor{cLLM}{HTML}{ff7f0e}
\definecolor{cLean}{HTML}{2ca02c}
\makeatletter
\def\leftcite{\@up[}\def\rightcite{\@up]}

\def\cite{\def\citeauthoryear##1##2{\def\@thisauthor{##1}%
             \ifx \@lastauthor \@thisauthor \relax \else##1, \fi ##2}\@icite}
\def\shortcite{\def\citeauthoryear##1##2{##2}\@icite}

\def\citeauthor{\def\citeauthoryear##1##2{##1}\@nbcite}
\def\citeyear{\def\citeauthoryear##1##2{##2}\@nbcite}

\def\@icite{\leavevmode\def\@citeseppen{-1000}%
 \def\@cite##1##2{\leftcite\nobreak\hskip 0in{##1\if@tempswa , ##2\fi}\rightcite}%
 \@ifnextchar [{\@tempswatrue\@citex}{\@tempswafalse\@citex[]}}
\def\@nbcite{\leavevmode\def\@citeseppen{1000}%
 \def\@cite##1##2{{##1\if@tempswa , ##2\fi}}%
 \@ifnextchar [{\@tempswatrue\@citex}{\@tempswafalse\@citex[]}}

\def\@citex[#1]#2{%
  \def\@lastauthor{}\def\@citea{}%
  \@cite{\@for\@citeb:=#2\do
    {\@citea\def\@citea{;\penalty\@citeseppen\ }%
     \if@filesw\immediate\write\@auxout{\string\citation{\@citeb}}\fi
     \@ifundefined{b@\@citeb}{\def\@thisauthor{}{\bf ?}\@warning
       {Citation `\@citeb' on page \thepage \space undefined}}%
     {\csname b@\@citeb\endcsname}\let\@lastauthor\@thisauthor}}{#1}}

\def\@biblabel#1{\def\citeauthoryear##1##2{##1, ##2}\@up{[}#1\@up{]}\hfill}

\def\@up#1{\leavevmode\raise.2ex\hbox{#1}}
\makeatother
\newcommand{\figw}{\textwidth}      
\newcommand{\tabw}{0.6\textwidth}   

\newcommand{\Lean}{Lean~4}

\newcommand{\Mbox}{\Box}

\makeatletter
\renewcommand{\paragraph}{\@startsection{paragraph}{4}{\z@}{1.2ex plus .5ex minus .2ex}{-1em}{\normalfont\normalsize\bfseries}}
\makeatother

\newcommand{\sref}[1]{\ref{#1}}   

\newcommand{\supp}{}
\newcommand{\mref}[1]{\ref{#1}}
\newcommand{\paper}{}
\newcommand{\preprintonly}[1]{#1}
\newcommand{\anon}[2]{#2}

\title{Hundreds of Times the Energy for Fewer Theorems:\\ LLM Provers vs.\ Automated Theorem Provers\\ in Computational Metaphysics}
\author{Christoph Benzm\"uller\\[2pt]
  \normalsize University of Bamberg \& Freie Universit\"at Berlin\\
  \normalsize \texttt{christoph.benzmueller@uni-bamberg.de}, \texttt{c.benzmueller@fu-berlin.de}}
\date{December 2026}

\begin{document}

\maketitle


\begin{abstract}
Large language models now prove competition mathematics in \Lean{} and have settled open problems with machine-checked proofs, in the vocabulary of Mathlib and at a cost reported in dollars, if at all.
We ask how such models perform far from Mathlib, and what a proof costs in energy.
The benchmark is computational metaphysics: 294 theorems and 45 non-theorems from a machine-checked analysis of G\"odel's ontological argument, short problems whose difficulty lies in higher-order modal reasoning, each in parallel formalisations for Isabelle/HOL, \Lean{} and higher-order automated theorem provers (ATPs), every LLM proof checked by a kernel. A second, unrelated family of 288 tasks, a deep embedding of HOL in HOL, serves as a control.
Eight open-weight models together prove 193 of the 294 theorems, the best of them 177; the ATPs prove 235 and Isabelle's Sledgehammer 229.
No theorem is proved only by a model in our runs: the four that a model reaches beyond the ATPs fall to the ATPs given the theory's earlier theorems as premises, and to native Sledgehammer.
On matched sets, each method charged for its work on exactly the theorems a model proves, a proof costs an ATP between 0.014 and 10.4\,mWh and a model between 1.1 and 109\,Wh, a factor of 594 at best and of five orders of magnitude at worst. More than 99\,\% of the 250\,kWh that all runs of this study consumed, pilots and ablations included, went into the arm that proves less.
On the residue the ATPs leave open, the strongest model adds a theorem for 6 to 11\,kWh, and a smaller model that only decomposes the goal into lemmas for the ATPs to close certifies more of them at 26\,Wh each.
These measurements suggest a cascade: the ATPs first, Sledgehammer on what they leave, and the model last---as a decomposer where the open goals need an intermediate lemma, as a prover where they do not, which the second family shows.
\end{abstract}

\section{Introduction}\label{sec:intro}

LLM-based provers for \Lean{} have advanced quickly. Trained with reinforcement learning on large corpora of formalised problems, systems such as DeepSeek-Prover~\cite{DeepSeekProverV15,DeepSeekProverV2}, Goedel-Prover~\cite{GoedelProverV2} and Kimina-Prover~\cite{Kimina25} report high pass rates on miniF2F~\cite{miniF2F22}. Agents built on frontier models have settled open problems from the Erd\H{o}s collection with \Lean{} proofs, nine of 353 in one attempt at a few hundred dollars each~\cite{Tsoukalas26}, and OpenAI has released 721 manuscripts claiming progress on 373 open problems, two fifths of them with \Lean{} proofs~\cite{OpenAIMath26}. In November 2026 Levent Alp\"oge released a proof of the Riemann Hypothesis, found working with Claude, as a \Lean{} library of 17 million lines that depends only on Mathlib; the Lean FRO and the Mathlib Initiative certify that statement and proof are correct, while the argument itself has yet to be written up and understood~\cite{Alpoge26,LeanRH26}.
Where these results are formal, they are stated in the vocabulary of Mathlib~\cite{Mathlib20}, the library the models are trained on, and what they cost is reported, if at all, in dollars rather than in energy.
This paper asks two questions that have received less attention. How do such provers perform on formal reasoning that does not resemble Mathlib? And what does a proof cost in energy, compared with the symbolic provers that have searched for proofs in higher-order logic for decades?

The benchmark comes from computational metaphysics, the machine-checked analysis of metaphysical arguments~\cite{FitelsonZalta07,KirchnerBenzmullerZalta19}, and was not built for benchmarking: 294 theorems and 45 non-theorems from the analysis of the ontological argument in the versions of G\"odel and Scott~\cite{Sobel04,BenzmullerScott25}, a classic of metaphysics: the attempt to prove the existence of a God-like being from a few axioms about ``positive'' properties.
Every problem exists in three parallel versions, generated from one source: as an Isabelle/HOL theory in the Archive of Formal Proofs~\cite{BenzmullerScottAFP25}, as a \Lean{} module, and as a TPTP THF problem, the input format of higher-order ATPs~\cite{SutcliffeBenzmuellerTHF10,BenzmullerLean26}.
The problems are short, with a handful of axioms and no lemmas to retrieve, but they quantify over properties across possible worlds and, in twelve of the 26 theories, over sets of properties: the benchmark thus tests reasoning rather than retrieval, in a vocabulary absent from Mathlib, whereas higher-order ATPs have been applied to such embeddings for more than a decade~\cite{BenzmullerPaleoECAI14}.

Three kinds of system can prove a formal theorem, and we compare them on the same problems. A \emph{proof assistant} such as Isabelle/HOL or \Lean{} checks a proof step by step. An \emph{automated theorem prover} (ATP) such as E, Vampire or LEO-II reads axioms and a conjecture and searches for a proof on its own; a proof assistant can call ATPs through a \emph{hammer}, in Isabelle the tool Sledgehammer, which hands them a goal with selected facts and reconstructs their answer inside the assistant. An \emph{LLM prover} writes a candidate proof in the assistant's language, which the assistant accepts or rejects.
A theorem counts as proved when the assistant has checked the proof or, for the ATPs, when the prover reports one in its own proof language. The 45 non-theorems, as the source labels them, are 35 statements refuted by countermodel and 10 that were open when the benchmark was built and have since been proved (\S\ref{sec:coverage}); the 35 test whether any system reports proofs that cannot exist.

\begin{figure}[t]
\centering
\includegraphics[width=0.8\figw]{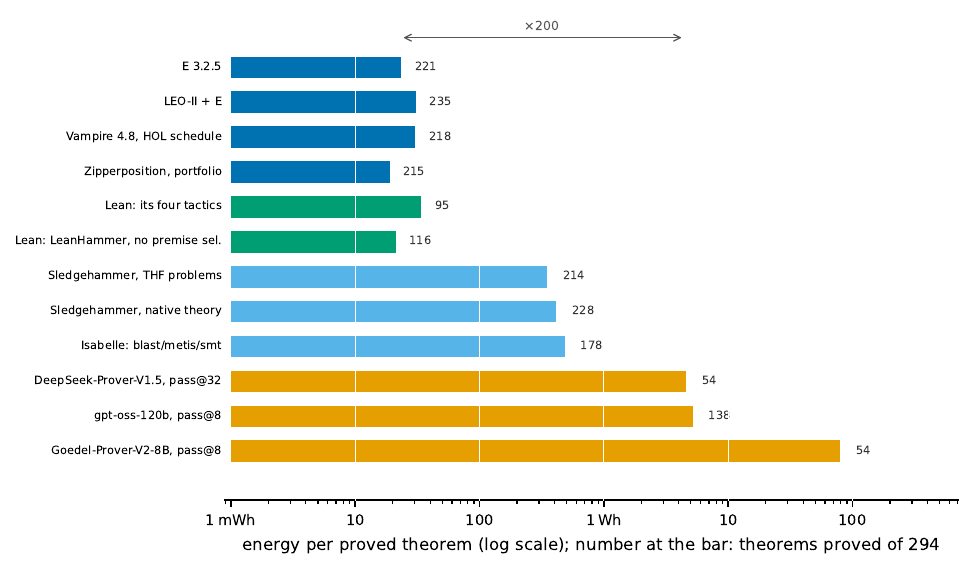}
\caption{First family. Energy per proved theorem, every method on the M4 Max: \texttt{powermetrics}, CPU and GPU, idle subtracted, failed attempts included. The number at each bar is theorems proved of 294; the symbolic counts differ from Table~\ref{tab:coverage-main}, which reports Helma and the M1 Pro. Symbolic methods at 60\,s; the LLMs are the MLX runs of \S\sref{sec:hardware}, V1.5 at pass@32 and the other two at pass@8 (hence 138 for gpt-oss-120b against 164 in Table~\ref{tab:coverage-main}).}
\label{fig:cost}
\end{figure}

The answers, in brief. On this benchmark the symbolic side, ATPs and Sledgehammer, proves more, and for hundreds to a hundred thousand times less energy per theorem (\S\ref{sec:coverage}, \S\ref{sec:energy}); the four theorems that one model reaches and no ATP does are reached by the ATPs once an intermediate step is supplied. What the measurements add is a finding about the \emph{role} of the model (\S\ref{sec:cascade}): on the theorems the ATPs leave open, it is worth its energy not as a prover but as a decomposer that writes the intermediate lemmas for the ATPs to close; on a second family of 288 tasks, many of whose open tasks are proved by induction, it is the other way round. Across the two families, which role pays tracks the structure of the open goals, not the size of the model.
Figure~\ref{fig:cost} shows it in one picture: every method measured by one instrument on one machine, and the cheapest methods are the ones that prove the most.

\section{The Benchmark}\label{sec:benchmark}

The argument is stated in higher-order modal logic and embedded in classical higher-order logic (HOL) by lifting formulas to predicates on possible worlds~\cite{BenzmullerCADE25}: a modal proposition becomes a function from worlds to truth values, and $\Mbox\varphi = \lambda w.\, \forall v.\; R\,w\,v \to \varphi\,v$ for the accessibility relation $R$. Twenty of the 26 theories are variants of the argument, following the notes of~\citeauthor{BenzmullerScott25}~\shortcite{BenzmullerScott25}, which vary the axioms, the modal logic (S5, S4 or K) and the quantifiers (actualist, possibilist, or, after Anderson, possibilist inside the definitions of essence and property inclusion only), and carry 213 of the 294 theorems; the other six accompany it (62 theorems of the embedding's metatheory, 16 on an evil being, three of Cantor's theorem).
Three words are used throughout: a \emph{theorem} is one of the 294; a \emph{problem} is a theorem in one of the three formats; a \emph{task} is a problem as handed to a model, with the context the model sees. A \Lean{} task is the text of the module and its imports with every theorem and its proof removed, so that only definitions, notation and axioms remain, followed by the statement to prove; the THF and Isabelle problems are built the same way. Every system must therefore prove each theorem from the axioms alone, and the comparison is made at the level of theorems, not of representations: each system receives the problem in the format it was built for.
An LLM proof counts only if its text contains no forbidden token (\texttt{sorry}, \texttt{admit}, new axioms and every other way of assuming a goal), the file compiles, and \texttt{\#print axioms} lists only Lean's three standard axioms and the theory's own; 123 of the 294 original proofs pass this check unchanged, and 169 of the other 171 once the earlier theorems they use are given.

\paragraph{A second family.}
To separate what is a property of these theories from what is a property of the comparison, a second family was built the same way from an unrelated Archive of Formal Proofs entry, \emph{HOL\_in\_HOL\_Deep}~\cite{HiHAFP26}, a deep embedding of higher-order logic in Isabelle/HOL: 288 tasks over ten theories, checked by the same rules. On it Sledgehammer proves 147 at 427\,mWh per proved theorem and gpt-oss-120b, asked for Isabelle proofs with 32 attempts per task, 141 at 25\,Wh, about sixty times as much for slightly less coverage (\S\sref{sec:family2}); of the 141 tasks Sledgehammer leaves open, the model proves 50 as whole proofs (\S\ref{sec:cascade}).

\section{Systems and Setup}\label{sec:setup}

The reference platform is a node of \anon{an academic HPC cluster}{the Helma cluster at NHR@FAU Erlangen} (2$\times$ AMD EPYC 9554, 128 cores; 4$\times$ NVIDIA H100), used exclusively and called \emph{Helma} below; the CPU systems also run on an Apple M1 Pro laptop and an M4 Max desktop, and on Helma the whole CPU suite is run three times (runs r1 to r3).

\paragraph{LLM provers and general reasoning models.}
We run four Lean provers, DeepSeek-Prover-V1.5-RL and V2-7B~\cite{DeepSeekProverV15,DeepSeekProverV2}, Goedel-Prover-V2 (8B and 32B)~\cite{GoedelProverV2} and Pythagoras-Prover (4B and 32B)~\cite{PythagorasProver}, and two general reasoning models, gpt-oss-120b~\cite{gptoss} and Qwen3-235B-A22B-Thinking~\cite{Qwen3}, each with its developers' prompt and sampling, with vLLM on the H100s.
Every model gets 32 samples per task, each an independent draw at the developers' sampling temperature, so that a model can fail on one attempt and succeed on the next (pass@32) and up to 32,768 answer tokens; the tasks include Mathlib's tactic modules, and every proof is checked strictly within 120\,s. On miniF2F-test the pipeline comes within about four points of V1.5's published rate (45.9\,\% against 50.0\,\% at pass@32).
As a non-LLM baseline in the same system, each of \texttt{grind}, \texttt{simp\_all}, \texttt{aesop} and \texttt{tauto} is applied once to each task with the theory's axioms as hypotheses. Lean's own hammer, LeanHammer~\cite{LeanHammer25}, runs without its premise selector, a remote service the compute nodes cannot reach, with the axioms as hypotheses instead; it ends its search within 7\,s of its own accord, so neither budget binds (\S\sref{sec:leanhammer}\supp{}).

\paragraph{Higher-order ATPs.}
LEO-II~\cite{LEOII08}, Leo-III~\cite{LeoIII21}, E~\cite{E19}, Vampire~\cite{Vampire13}, Zipperposition~\cite{Zipperposition21} and cvc5~\cite{cvc5-22} run on the THF problems with 10\,s and 60\,s per problem, in the versions bundled with Isabelle 2025-2, which is what Sledgehammer calls, and in the latest releases; LEO-II and Leo-III call E as partner. Both were developed further on this very benchmark by their maintainers (generic improvements, which raise the provers' results across the TPTP library as well), so we also run the reference versions LEO-II 1.8.0 and Leo-III 1.7.18, which predate that work. Multi-core configurations are reported apart.
Sledgehammer~\cite{Sledgehammer10} runs in two settings: in the native Isabelle theories, where it sees the definitions and the HOL library in context (M1 Pro, one job), and on the same THF problems as the ATPs, with the definitions of the embedding unfolded first. A proof it finds counts only if Isabelle replays it within a second time limit, the \emph{preplay} limit, whose default of 5\,s turns out to be a lever of its own (\S\ref{sec:conclusion-limitations}).

\paragraph{Energy.}
Energy is read from the processors' counters (RAPL) and the GPUs on Helma, every 10\,s and every second, and from \texttt{powermetrics} on the Apple machines. Every energy figure is net of idle power and includes the energy of failed runs: \emph{per problem} divides a method's energy by the 294 problems, \emph{per proof} by the number of theorems it proves. The protocol was fixed before the main runs (Appendix~\sref{app:protocol}), the runs added later are marked where they appear, and \anon{the scripts that regenerate every number, table and figure accompany the supplement; the raw data (0.9\,GB) follow with a DOI}{data and scripts that regenerate every number, table and figure accompany the supplement}.

\section{Coverage: Who Proves What}\label{sec:coverage}

\begin{table}[t]
\centering
\footnotesize
\setlength{\tabcolsep}{4pt}
\begin{tabular*}{\tabw}{@{\extracolsep{\fill}}lrr@{}}
\toprule
System & 10\,s & 60\,s \\
\midrule
\multicolumn{3}{@{}l}{\emph{Higher-order ATPs on the THF problems}}\\
LEO-II, E partner            & 224 & \textbf{235} \\
E                            & 218 & 220 \\
Vampire, HOL schedule        & 217 & 217 \\
Zipperposition, portfolio    & 213 & 215 \\
Leo-III, E partner           & 187 & 202 \\
cvc5                         & 151 & 153 \\
\emph{all of them together} & 233 & 235 \\
\midrule
\multicolumn{3}{@{}l}{\emph{Inside the proof assistants}}\\
Sledgehammer, on the THF problems   & 211 & 215 \\
Sledgehammer, in the native theory  & 186 & 207 \\
Isabelle: \texttt{blast}/\texttt{metis}/\texttt{smt}     & 13 & 153 \\
Lean: its four tactics (\S\ref{sec:setup}) & 93 & 95 \\
Lean: LeanHammer, no premise selection & 116 & 116 \\
\midrule
\multicolumn{3}{@{}l}{\emph{LLMs writing Lean proofs, pass@32}}\\
Qwen3-235B, general model    & \multicolumn{2}{c}{\textbf{177}} \\
gpt-oss-120b, general model  & \multicolumn{2}{c}{164} \\
Goedel-Prover-V2-32B         & \multicolumn{2}{c}{126} \\
Pythagoras-Prover-32B        & \multicolumn{2}{c}{116} \\
DeepSeek-Prover-V2-7B        & \multicolumn{2}{c}{77} \\
Goedel-Prover-V2-8B          & \multicolumn{2}{c}{69} \\
DeepSeek-Prover-V1.5-RL-7B   & \multicolumn{2}{c}{54} \\
Pythagoras-Prover-4B         & \multicolumn{2}{c}{39} \\
\emph{all eight together}   & \multicolumn{2}{c}{193} \\
gpt-oss-120b writing Isabelle proofs & \multicolumn{2}{c}{70} \\
\bottomrule
\end{tabular*}
\caption{First family. Theorems proved of 294 by each system's strongest configuration. ATPs: Helma, median of three runs, Isabelle-bundle versions. Sledgehammer on the M1 Pro one problem at a time, Isabelle's tactics four at a time. LLMs: Helma, 32 attempts of up to 32,768 tokens, every proof kernel-checked. Every configuration and machine: Table~\sref{tab:coverage}.}
\label{tab:coverage-main}
\end{table}

Table~\ref{tab:coverage-main} gives the coverage of the strongest configuration of every system (every configuration, version and machine: Table~\sref{tab:coverage}\supp{}) and answers the first question in its first and last block: together the ATPs prove 235 of the 294 theorems at 60\,s, the same 235 on all three machines, and the strongest single configuration, LEO-II with E as its partner, reaches all 235 by itself; the eight LLMs together prove 193 and the best of them 177. In between, Sledgehammer proves 207 in the native theory and 215 on the THF problems with the definitions unfolded, 229 in the two settings together, and the native setting proves three theorems that no ATP configuration proves (\S\sref{sec:sledgehammer}\supp{}); on the Lean side the hammer proves 116 and the four tactics 95, 122 together, none of them beyond the ATPs. The ATPs' proofs are not kernel-checked (\S\ref{sec:setup}), but 229 of their 235 theorems are also proved by a kernel-checked method, so the asymmetry concerns at most six theorems.

\paragraph{The models.}
The two strongest LLMs are general reasoning models, not specialised provers: Qwen3-235B with 177 and gpt-oss-120b with 164, ahead of Goedel-Prover-V2-32B with 126 and Pythagoras-Prover-32B with 116; the small specialised models trail (77, 69, 54 and 39). Five of the models run on both this benchmark and the one they were built for, at the same sample budget (Figure~\sref{fig:homeaway}\supp{}): the three specialised Lean provers, strong on miniF2F, fall by 26 to 41 points on our tasks, the two general reasoning models rise by 15 and 32 points. The specialised training that pays off on competition mathematics does not carry over to these problems: the specialised provers fail at the surface of the embedding, misused modal operators and references to withheld theorems, which competition mathematics never shows them (\S\sref{sec:llmprove}\supp{}).

\paragraph{Is the difference robust?}
Across repetitions and machines, yes: the three runs on Helma agree to within 2 theorems in every one of the 58 sound configuration--budget pairs, the 24 single-core configurations agree across the three machines to within 5 theorems at 60\,s, and a second seed of gpt-oss-120b proves 162 theorems against the first seed's 164 (\S\sref{sec:hardware}\supp{}). Prover versions matter more than machines: the versions of LEO-II and Leo-III that predate their development on this benchmark prove 32 to 68 fewer (Table~\sref{tab:coverage-more}); the thirteen single-core configurations of the four provers never developed on it prove 231 together.
Across statements, the test has to respect that the 294 theorems are 73 statements in up to 20 forms each, so that one insight can move 20 columns at once. We therefore resample the 73 statements with replacement (10,000 draws, each taking all forms of a statement) and use a sign test over the statements. The difference between the two kinds of system holds: the ATPs prove 42 theorems more than all eight models together (95\,\% interval 15 to 72; 13 statements to 1, $p = 0.002$), the primary comparison, the one the protocol was planned for; secondary, E alone at 60\,s proves 43 more than the best model (13 to 79; $p = 0.03$, or 0.053 with Holm's correction over the three tests of this paragraph). The finer ranking does not: Qwen3-235B's 13 theorems over gpt-oss-120b correspond to an interval of $-7$ to 37 and a 7:7 split of the statements ($p = 1.0$), although a McNemar test over the 294 columns would call the difference significant ($p = 0.04$), which illustrates the dependence the clustering removes (\S\sref{sec:separates}). Our claims therefore concern the two kinds of system, not the ranking of individual models or provers.

\paragraph{What a model reaches that the ATPs do not.}
Four theorems are proved by an LLM and by no ATP, and all four are the same statement: Th2 of the second G\"odel variant---that if anything is God-like, then necessarily something is---in its actualist, possibilist, Anderson-quantified and S4 forms~\cite{BenzmullerScott25}. Only Qwen3-235B finds them, in 1 to 5 of its 32 attempts each.
They are not beyond the symbolic side. Given the earlier theorems of their theory as premises, the ATPs prove all four; native Sledgehammer, run on the open theorems alone, reaches up to two of them in a minute and, given 600\,s, the S4 form as well, in six of six runs, with a proof of six facts that \texttt{metis} replays in under a second (\S\sref{sec:longbudgets}\supp{}).
What is missing from the axioms alone is an intermediate step, which the model supplies within its 32 attempts and Sledgehammer within a longer budget, at a fraction of the model's energy (\S\ref{sec:cascade}). This is the observation the cascade of \S\ref{sec:cascade} builds on.

\paragraph{Soundness, and the behaviour on false statements.}
On the 35 refuted non-theorems no configuration claims a proof, with one exception: Vampire 4.8 on all cores reports \emph{Theorem}, indicating a bug, for 14 of them at 60\,s on the 128-core node; Vampire 5.1 makes no such claim, every single-core configuration is sound on every machine, and LeanHammer claims none either. The symbolic side also answers the other direction of the question, one the protocol never puts to the models: Nitpick, Isabelle's model finder, refutes 35 of the 45.
No LLM proof of a non-theorem is accepted either, but not because the models hold back: they attempt the 35 false statements exactly as they attempt the theorems, and in 8{,}927 of their 11{,}520 attempts on all 45 non-theorems the model writes a proof that only the kernel rejects, with the failure profile of the theorems the models fail (\S\sref{sec:nitpick}\supp{}).
The 10 formerly open problems have meanwhile been shown to be theorems, in a study of their own~\cite{BenzmullerOpenQuestions26}; no single-core configuration proves any within 60\,s and no LLM proves any at all (Table~\sref{tab:coverage-more}).

\paragraph{Lean version, contamination, and where the attempts fail.}
The LLMs are not disadvantaged by the Lean version: re-checked under Lean~4.9 with Mathlib~v4.9.0, no run loses a theorem, and the union rises from 193 to 196 (\S\sref{sec:drift}).
Nor can the models have seen these proofs during training: the \Lean{} and THF formalisation was released in September 2026~\cite{BenzmullerLean26}, after the training cut-off of every model, the task hides the proof in any case, and over the 246 accepted proofs of the three fully recorded runs the median similarity of a proof to its original is 0.14 and none is identical (\S\sref{sec:contamination}). Any contamination could only have helped the models, which nevertheless prove 42 theorems fewer than the provers. Where the attempts fail is at the logic's surface: 36\,\% of the 50{,}700 rejected attempts fail with a type mismatch, almost all at the modal operators (Figure~\sref{fig:llmoutcomes}).

\paragraph{Earlier theorems as premises.}
In the source theories each theorem may use the ones proved before it; our tasks hide them. In an ablation each problem also receives every theorem proved earlier in its theory as an axiom (8.2 on average, up to 31).
The residue then almost vanishes: the ATPs together prove 292 of the 294 theorems, among them 57 of the 59 they miss without premises. Sledgehammer on the THF problems rises from 192 to 232, gpt-oss from 164 to 238, while V1.5 falls from 54 to 42 and Lean's four tactics from 95 to 84.
Premises help both sides, the ATPs more, and with them no LLM proves a theorem the ATPs miss, the four above included (\S\sref{sec:premises}). What the residue needs is a lemma, not a longer search.

\section{Energy: What a Proof Costs}\label{sec:energy}

\begin{table}[t]
\centering
\footnotesize
\setlength{\tabcolsep}{1.5pt}
\begin{tabular}{@{}lrrrrr@{}}
\toprule
& \multicolumn{2}{c}{energy per} & \multicolumn{2}{c}{per run / attempt} & spent on \\
\cmidrule(lr){2-3}\cmidrule(lr){4-5}
System & problem & proof & succ. & failed & failures \\
\midrule
\multicolumn{6}{@{}l}{\emph{Higher-order ATPs at 10\,s, Helma CPU node (mWh)}}\\
E                       & 6.5  & 8.8   & 0.7  & 23.1 & 92\,\% \\
Vampire-hol             & 6.7  & 9.1   & 0.8  & 22.7 & 91\,\% \\
Zipperposition          & 8.2  & 11.3  & 2.4  & 23.4 & 79\,\% \\
LEO-II                  & 10.9 & 14.3  & 6.4  & 25.4 & 55\,\% \\
Leo-III-E               & 22.8 & 35.8  & 10.2 & 44.9 & 72\,\% \\
\midrule
\multicolumn{6}{@{}l}{\emph{The same at 60\,s (mWh)}}\\
E & 36.2 & 48.3 & 3.1 & 134 & 93\,\% \\
Vampire-hol & 38.8 & 52.3 & 1.7 & 145 & 97\,\% \\
Zipperposition & 20.3 & 27.7 & 3.8 & 65 & 86\,\% \\
LEO-II & 48.0 & 60.1 & 25.6 & 137 & 57\,\% \\
Leo-III-E & 94.9 & 138.1 & 12.8 & 275 & 91\,\% \\
\midrule
\multicolumn{6}{@{}l}{\emph{LLMs at pass@32 on Helma (Wh; per attempt in mWh)}}\\
V1.5-RL-7B              & 0.99 & 5.4  & 37  & 31  & 95\,\% \\
gpt-oss-120b            & 5.6  & 10.0 & 124 & 196 & 80\,\% \\
Qwen3-235B              & 180  & 298  & 2{,}691 & 6{,}597 & 88\,\% \\
Goedel-Prover-V2-32B    & 46   & 108  & 501 & 1{,}657 & 94\,\% \\
Pythagoras-Prover-32B   & 100  & 254  & 848 & 3{,}510 & 96\,\% \\
DeepSeek-Prover-V2-7B   & 21   & 82   & 378 & 699 & 95\,\% \\
Goedel-Prover-V2-8B     & 47   & 200  & 394 & 1{,}541 & 98\,\% \\
Pythagoras-Prover-4B    & 99   & 743  & 595 & 3{,}147 & 100\,\% \\
gpt-oss-120b, Isabelle  & 17   & 70   & 192 & 532 & 99\,\% \\
\quad with premises     & 16   & 55   & 230 & 515 & 98\,\% \\
\bottomrule
\end{tabular}
\caption{First family. Energy per problem, per proved theorem and per run or attempt. ATPs: run r1, package + memory, idle subtracted, apportioned by CPU time. LLMs: the whole node (GPUs, host CPUs, the check of every attempt), idle subtracted, shared over attempts by generated tokens. One ATP run is one problem; an LLM makes 32 attempts per problem.}
\label{tab:energy}
\end{table}

Table~\ref{tab:energy} answers the second question with three quantities: the energy \emph{per problem} and \emph{per proof} of \S\ref{sec:setup}, and \emph{per attempt}, the cost of one ATP run or one LLM sample. Failures dominate the first two: a successful E or Vampire run takes 0.3\,s on average, a failed one its full limit, so both spend about 90\,\% of their energy on problems they do not solve, an LLM 50 to 91\,\%.

\paragraph{Where the gap comes from.}
A theorem proved by the cheapest LLM, V1.5, costs 5.4\,Wh, 150 to 610 times what it costs an ATP given 10\,s per problem and 39 to 195 times at 60\,s.
The gap does not come from the cost of a single attempt: for V1.5 one attempt costs 31 to 37\,mWh, only 1.4 to 5 times one ATP run. It comes from the 32 attempts per problem and their low success rate. V1.5 is accepted in 4.4\,\% of its attempts and reaches 18\,\% of the problems, against 73 to 80\,\% of the problems for the four strongest ATPs. The stronger models cost more per proof rather than less: gpt-oss-120b 10\,Wh for its 164 theorems, Goedel-32B 108\,Wh, Pythagoras-32B 254\,Wh and Qwen3-235B 298\,Wh. The small specialised models, with their long chains of thought, cost 82 to 743\,Wh, two thousand to eighty-five thousand times an ATP at 10\,s.
Sledgehammer costs 106 to 414\,mWh per proved theorem on the Apple machines, roughly ten to forty times a single ATP there, because it runs several provers at once and reconstructs the proof; on the M4 Max, where every method is measured alike (Figure~\ref{fig:cost}), the factors between the ATPs and the LLMs are a few hundred to fifteen thousand (\S\sref{sec:apple}\supp{}).

\begin{figure}[t]
\centering
\includegraphics[width=0.75\figw]{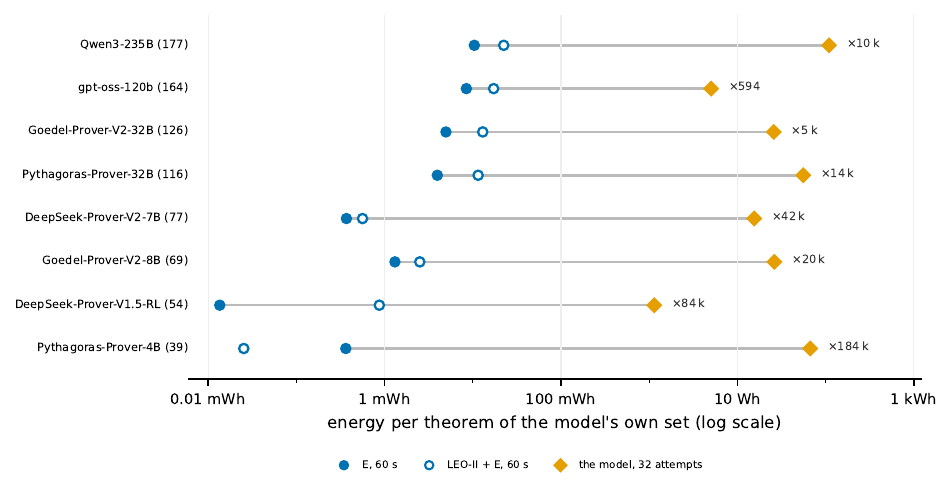}
\caption{First family. Matched energy: each method charged only for its work on the set of theorems the model proved (count in parentheses). Model: 32 attempts per theorem on Helma; E and LEO-II\,+\,E: 60\,s per problem, run~r1, the time limit charged where a prover fails. The line is the factor against E, the prover never tuned on these theories (\S\ref{sec:setup}); numbers in Table~\sref{tab:matched}.}
\label{fig:matched}
\end{figure}

\paragraph{The same theorems, not the same number of them.}
Table~\ref{tab:energy} divides each method's energy by the theorems it proves, so a prover's average runs over the 187 to 235 it reaches, including its hardest, and a model's over the 39 to 177 it manages. Since every theorem an LLM proves is also proved by a prover, with the four exceptions of \S\ref{sec:coverage}, the sets can be matched: each method is charged only for its work on the model's own set, and a prover that fails on one of those theorems is charged its full time limit (Figure~\ref{fig:matched}).
On matched sets the gap is wider than the averages suggest, and it varies with the strength of the model. The weakest models prove only theorems that cost a prover a few hundredths of a milliwatt-hour: the 54 theorems of DeepSeek-Prover-V1.5 cost E 0.014\,mWh each, so the ratio reaches five orders of magnitude. The strongest models are the exception: the 164 theorems of gpt-oss-120b cost E 8.5\,mWh each and the 177 of Qwen3-235B 10.4\,mWh, and of all models gpt-oss has the smallest ratio, 594. The factors are against E, never tuned on these theories (\S\ref{sec:setup}) and the cheaper of the two provers on seven of the eight sets.
A model's energy on a matched set is its run's energy apportioned by generated tokens; apportioned by attempt count instead, gpt-oss-120b's 5.0\,Wh per theorem on its set become 5.8 and the smallest factor rises from 594 to 683. A prover's is apportioned by the CPU time of each run (by wall time, E's figures move by 3 to 5\,\%). The per-proof figures of Table~\ref{tab:energy} involve no apportioning at all. The LLM figures are net of idle power, like the ATPs' (gross, V1.5 costs 9\,Wh per proof), and count inference only, not the training, which costs more~\cite{Strubell19,GreenAI20} but is paid once; both caveats widen the gap.

\paragraph{The provers' budget, and the models'.}
A natural objection is that the comparison grants a prover 10 or 60\,s but a model 32 attempts. The energy a model spends on one problem, about 1\,Wh for V1.5, buys a prover roughly an hour of CPU; given that hour (Table~\sref{tab:coverage-more}), each prover gains five theorems or fewer over its minute, the best single configuration, Vampire with 227, is still short of the 235 the ensemble proves in a minute, and of the 59 theorems the ensemble leaves open, these runs prove none. Within the tested configurations, what the provers do not reach in a minute they do not reach in an hour.
The mirror objection is that 32 attempts are few for a model. The curve flattens: gpt-oss-120b proves 93 theorems at pass@1, 130 at pass@4, 156 at pass@16 and 164 at pass@32; Qwen3-235B 78, 133, 169 and 177. Each doubling beyond 16 buys seven or eight theorems for twice the energy; the 71 theorems from gpt-oss-120b's 164 to the ATPs' 235 would take nine or ten further doublings.

\section{Where an LLM Is Worth Its Energy: a Cascade}\label{sec:cascade}

The measurements above suggest an order of use rather than a choice between the two kinds of system: the higher-order ATPs are the cheapest stage and the one with the widest coverage, so they run first, and the LLM only on what they leave open.
We lay out three stages, each seeing only the problems the cheaper stages left open, and measure each: (1)~the \emph{higher-order ATPs}, directly on the problems and, as stage~1b, through Sledgehammer on what they leave; (2)~the \emph{LLM prover} on what remains, the arrangement one would expect; (3)~a \emph{hybrid}, in which the LLM writes a proof sketch of intermediate lemmas, in the style of Draft, Sketch, and Prove~\cite{DSP23}, and higher-order ATPs close or refute each lemma.
In the hybrid the LLM proposes the intermediate lemmas as Isabelle \texttt{have} statements without proofs; each is proved by Sledgehammer in the task's own context, a step it does not close ends the attempt, and the assembled proof is certified as a whole by the kernel.

\begin{figure}[t]
\centering
\includegraphics[width=0.75\figw]{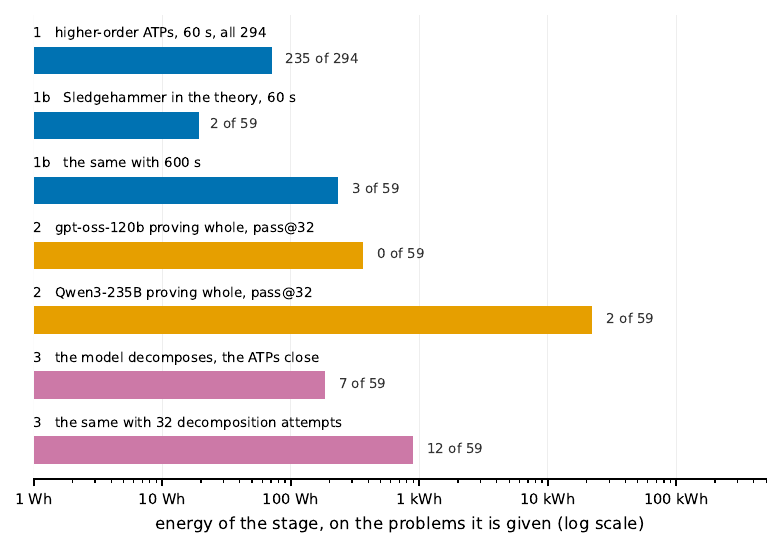}
\caption{First family. The cascade stage by stage: what each stage costs on the problems it is given and how many it closes. Stage~1 is the five provers of Table~\ref{tab:energy} at 60\,s on all 294 theorems; every later stage sees only the 59 they leave open. Energy net of idle power: RAPL on Helma for stages~1, 1b and~2, \texttt{powermetrics} on the M4 Max for the hybrid, with 8 and with 32 decomposition attempts (\S\sref{sec:cascade-shares}).}
\label{fig:cascade}
\end{figure}

\paragraph{Stages 1 and 2: the provers, and the model as a prover.}
Stage~1 with the five provers of Table~\ref{tab:energy} costs 70.0\,Wh at 60\,s for all 294 problems and proves 235; all sound ATP configurations on Helma together leave 59 theorems open. Those 59 lack a step rather than depth: given the earlier theorems of their theory as premises the ATPs prove 57 of them---premises that are a decomposition found by hand---and their published proofs are the longer ones of the benchmark, a median of 40 words against 18.
Stage~1b, native Sledgehammer on exactly those 59, closes 3 of them on the M1 Pro, 5 on the M4 Max and 2 on Helma, for 18.2 to 36.8\,Wh; given 600\,s instead of 60 it closes 7 on the M1 Pro (\S\sref{sec:longbudgets}).
Stage~2 on the 59, measured on Helma, costs gpt-oss-120b 363\,Wh for not a single theorem and Qwen3-235B 22.1\,kWh for two, 11\,kWh per theorem, or 6\,kWh per theorem read off Qwen's full run: twenty to forty times the model's average cost per proof (\S\sref{sec:cascade-shares}).

\paragraph{Stage 3: the same model as a decomposer.}
The four theorems an LLM proves and no ATP configuration does are exactly the case the hybrid is for: asked only to decompose, gpt-oss-120b, which proves none of the four as a whole proof, produces the intermediate lemmas for all four (e.g.\ that God is its own essence and that necessary existence is positive), Sledgehammer closes every step, and the kernel certifies all four.
On the 59 problems open after stage~1, gpt-oss-120b decomposes each into intermediate lemmas (8 attempts), the ATPs close every step, and the kernel certifies the whole. The decomposition stage cost 130\,Wh, the proving stage 53\,Wh, 183\,Wh in all, and the hybrid certified \textbf{7 of the 59} (Figure~\ref{fig:cascade}); two repetitions certified 10 and 8, for 189 and 192\,Wh, 19 and 24\,Wh per theorem. The same gpt-oss-120b, asked to prove them whole in \Lean, certifies none of the 59; in Isabelle, the language of its sketches, it proves 70 theorems whole, not 164. The 20B model proves none of the 59 whole either, for 782\,Wh on Helma, 2.2 times the 120B's, and 1{,}965\,Wh on the M4 Max, eleven times its decompositions there (\S\sref{sec:cascade-shares}). The hybrid thus closes more theorems than whole-proof generation, at 26\,Wh per theorem, a two- to four-hundredth of the whole-proof LLM's cost per added theorem. Two of its seven theorems are proved by no other method within the protocol; outside it, native Sledgehammer reaches them with 1{,}200\,s, or with 600\,s and a 60\,s preplay limit (\S\sref{sec:longbudgets}).
Given 32 decomposition attempts instead of 8, it certifies \textbf{12 of the 59} in the run reported here and 13 in a second run of the same configuration, for 887\,Wh in all, 74\,Wh per theorem: four times the attempts cost 4.9 times the energy for five to six theorems more, three of which no other method we ran proves (\S\sref{sec:cascade-shares}). With gpt-oss-20b as the decomposer, a sixth of the size, it certifies 5 and 6 of the 59 in two runs, 5 of the 7 each time, at 37 to 44\,Wh each; three quarters of the small model's attempts yield no sketch, so its decomposition costs more (177 and 180 against 130 and 134\,Wh), not less. In \Lean{} the model writes the same lemmas, but \Lean{}'s automation closes none of the steps: 0 of the 59 for 118\,Wh (\S\sref{sec:cascade-shares}). The 59 are variants of 14 statements, and all the hybrid certifies, in any run, of three.

\paragraph{The second family: where the roles swap.}
On the second family, where both roles are measured in Isabelle, the same hybrid adds nothing. Native Sledgehammer at 60\,s leaves 141 of its 288 tasks open, and on those 141 the whole-proof model does what it cannot do on the first family: gpt-oss-120b proves 50 of them for 2{,}185\,Wh, 44\,Wh per task. Ten minutes of Sledgehammer per task instead of one prove 6 of the 141, for 301\,Wh, and only 2 of the 50 the model proves whole: the open tasks are not a matter of symbolic budget. Asked to decompose those same 141 instead, it does produce usable lemmas---Sledgehammer closes at least one in 85 of the 141 tasks and every one it proposes in 31---but the kernel certifies only 2, both of which the model also proves whole, so the decomposition adds no task, for 608\,Wh.
The difference follows the shape of the open goals. Of the 141, 74 are proved by induction in the development, and the hybrid's sketch, a flat list of \texttt{have} lemmas each closed by one Sledgehammer call, has no place for an induction: it can state no induction hypothesis and no step that uses one. The 31 tasks where every lemma closes and the goal still does not follow show exactly this, 22 of them inductive in the development; the two the hybrid certifies are one-line \texttt{simp} proofs there, while 29 of the 50 the whole-proof model proves are inductive ones. Of the 59 open theorems of the first family, not one has an inductive published proof (\S\sref{sec:hybrid-family2}\supp{}).

\section{Related Work}\label{sec:related}

\emph{LLMs with hammers.} Thor~\cite{Thor22} lets a language model call Sledgehammer inside a proof search; Magnushammer~\cite{Magnushammer24} replaces Sledgehammer's fact selection with a learned one; Baldur~\cite{Baldur23} generates and repairs whole proofs; DSP~\cite{DSP23} turns informal proofs into sketches whose gaps Sledgehammer closes; Minilang~\cite{Minilang26} confines the model to a small declarative proof language whose steps the automation closes. All evaluate on competition mathematics or on Isabelle's own libraries, and none compares with higher-order ATPs run directly on the same problems or measures the energy of a certified proof.

\emph{Lean provers and proof agents.} DeepSeek-Prover, Goedel-Prover and Kimina-Prover train on Mathlib-style problems and report pass@$k$, sometimes token budgets, never energy. Beyond these single-shot provers, agents that let a frontier model search with the assistant in the loop have begun to settle open problems~\cite{Tsoukalas26,OpenAIMath26}; both lines report cost in dollars where they report it at all, and both work in the vocabulary of Mathlib. Benchmarks have begun to leave it:\preprintonly{ research-level \Lean{} projects~\cite{RLMEval25} reach a best pass rate of 10\,\%;} on verification conditions from systems code in Isabelle, \Lean{} and Rocq~\cite{NTP4VC26}, Sledgehammer proves more than any LLM prover, as here; on classical theorems with their premises made explicit~\cite{TheoremBench26}, the premises' effect depends on the model, as in our ablation. Neither measures energy.

\emph{Energy of AI.} For theorem proving, the closest work estimates, but does not measure, the carbon cost of an LLM prover~\cite{Veritas26}, or compares FLOPs of LLMs and an LLM-plus-SMT pipeline on logic puzzles~\cite{McGinness25}.

\emph{Embeddings and ATPs.} Shallow semantic embeddings of non-classical logics in HOL made higher-order ATPs usable for modal and deontic reasoning~\cite{BenzmullerCADE25,LogiKEy20}; the ontological argument has served as a test case since~\citeauthor{BenzmullerPaleoECAI14}~\shortcite{BenzmullerPaleoECAI14}, and abstract object theory has been embedded the same way~\cite{KirchnerAOT22}.

\section{Conclusion}

The measurements yield three findings. First, on a formalisation from computational metaphysics released after their training cut-off, today's open LLM provers prove fewer theorems than higher-order ATPs, the best of them 177 of 294 against the provers' 235, and the proofs they do find cost more energy. Charged for exactly the theorems each model proves, a proof costs a model 594 times what it costs E at best and five orders of magnitude more at worst. The gap comes from the attempts a model needs for a certified proof, not from the cost of one attempt. Of the 250\,kWh that every run of this study with an energy sampler consumed, pilots and ablations included, over 410{,}000 recorded proof attempts, more than 99\,\% went into the arm that proves less.

Second, reach. No theorem of the benchmark is proved only by a model in our runs: the four that one model reaches beyond the ATPs are proved by the ATPs with premises, by native Sledgehammer and by the hybrid. Certainty comes from the kernel, not from the method that produced the proof: the one unsound system in these experiments was a prover, Vampire~4.8's portfolio on all cores.

Third, the role of the model. Placed after the symbolic stages as a prover, it adds 0 to 2 of the 59 open theorems at 6 to 11\,kWh each; as a decomposer, with the provers closing its intermediate lemmas, it certifies 7 to 10 of them with 8 attempts and 12 to 13 with 32, at 19 to 74\,Wh each; the model a sixth its size proves none whole and certifies 5 to 6 as a decomposer. On the second family the roles swap: where 74 of the 141 open tasks are proved by induction and a flat list of lemmas cannot carry one, the decomposition certifies 2, the same model proving whole 50. On these two families, which role pays tracks the structure of the open goals, not the size of the model; with 14 statements behind the 59 and three behind every theorem the hybrid certifies, this is a hypothesis for further families, not an established result.

\paragraph{Limitations.}\label{sec:conclusion-limitations}
The benchmark is one theory family of computational metaphysics; the second, unrelated family\preprintonly{, whose source development is co-authored by the present author,} shows the same pattern on the symbolic baseline and the Isabelle LLM arm. The hybrid is one decomposition procedure, a flat list of lemmas each closed by one Sledgehammer call, not LLM-guided proof planning in general, and measured in Isabelle, the one assistant with a closer of Sledgehammer's strength (\S\sref{sec:cascade-shares}). We test open-weight models up to 235B, not closed frontier models, and each attempt is a single shot: no repair loop, no agentic tool use, no checker feedback. An ATP's proof counts when the prover reports one, an LLM's only when the kernel accepts it; Sledgehammer, which Isabelle replays, is the checked symbolic baseline. The protocol's defaults are a lever on the symbolic side: Sledgehammer's standard preplay limit of 5\,s discards 7 of the 14 proofs it finds at ten minutes on the M1 Pro, and a limit of 60\,s recovers two but costs three others (\S\sref{sec:longbudgets}\supp{}). We report the protocol's budgets throughout and the longer ones apart; where the two differ, it is the provers that are understated, not the models.

\paragraph{AI assistance.}
Claude (Anthropic) was used to edit and polish the author's text, in over five hundred rounds of dialogue, and to assist with the experiment scripts; the author is responsible for all content.

\section*{Data and code}
The three formalisations of the benchmark (Isabelle/HOL, \Lean{} and TPTP THF), the task files, the second family, the scripts of the runs, the script that checks every number of this paper against the data and the one that regenerates every table and figure are the ancillary files of this arXiv submission. The raw data they work on---the recorded verdict of every prover run and every LLM attempt and the energy time series of every job, about 0.9\,GB---are archived on Zenodo, \url{https://doi.org/10.5281/zenodo.24950688}.

\section*{Acknowledgements}
The author gratefully acknowledges the scientific support and HPC resources provided by the Erlangen National High Performance Computing Center (NHR@FAU) of the Friedrich-Alexander-Universit\"at Erlangen-N\"urnberg (FAU) under the NHR project MTEEA. NHR funding is provided by federal and Bavarian state authorities. NHR@FAU hardware is partially funded by the German Research Foundation (DFG) -- 440719683. The author thanks David Fuenmayor for the access to these resources. This work received no dedicated funding.

\appendix
\section{Experimental Protocol}\label{app:protocol}

The protocol was fixed on 16 October 2026, before the final runs, and planned backwards from the claims of the paper, so that every number, table and figure is computed from one compatible data set by one script. The raw data, the scripts and the script that regenerates every table and figure are in the accompanying archive. This section states the protocol as it was realised and marks, in parentheses, where the runs departed from the plan.

\subsection{Claims and the data they rest on}
Table~\ref{tab:claims} lists the fourteen claims the protocol was planned backwards from and, for each, the data it rests on; where the realisation departed from the plan, the parentheses say how.

\begin{table*}[t]
\centering\small
\begin{tabular}{@{}p{0.04\textwidth}p{0.40\textwidth}p{0.50\textwidth}@{}}
\toprule
& Claim & Data \\
\midrule
C1 & Coverage on the 294 theorems & verdict per problem for every system, version, configuration, budget and platform \\
C2 & Overlap and residue & C1 with one problem identifier across THF, \Lean{} and Isabelle \\
C3 & Soundness (no proof claimed for a refuted statement) on the 45 non-theorems & all ATPs, countermodel finders, Lean's automation and Sledgehammer, all LLMs on the non-theorems \\
C4 & Energy per problem, per proof, on failures & node energy time series; start, end and CPU time of every run; idle power of every job \\
C5 & Where an LLM attempt spends its energy & tokens of reasoning and of code; generation and check times per attempt \\
C6 & Coverage over budget & per-run times (ATPs); verdicts in sample order (LLMs) \\
C7 & Scaling with model size and kind & all models under one protocol \\
C8 & Robustness across hardware & C1 and C4 on three platforms (planned: four) \\
C9 & Effect of prover versions & C1 and C4 per version set \\
C10 & Ablations & premises; \Lean{} version drift; definitions unfolded for Sledgehammer (planned in addition: the modal notation unfolded for the LLMs, not run) \\
C11 & Energy-matched comparison & the ATPs at 10, 60, 600 and 3{,}600\,s on one machine; two LLMs run on the residue alone (planned: the ATPs at 600\,s and one LLM at pass@512 on the residue) \\
C12 & Energy-aware cascade & per-problem energy and verdicts; the hybrid and the stages measured on the residue \\
C13 & Validity of the LLM setup & reproduction of published miniF2F results; error taxonomy; contamination check \\
C14 & Repeatability and significance & three repetitions of the CPU suite; bootstrap intervals and sign tests over the statements (planned: McNemar tests, reported only as the contrast in \S\mref{sec:coverage}\paper{}) \\
\bottomrule
\end{tabular}
\caption{The claims of the paper and the data each of them rests on, as planned; deviations in the realisation in parentheses.}
\label{tab:claims}
\end{table*}
\paragraph{Deviations from the plan.} Four items of the plan were not realised, each marked in Table~\ref{tab:claims}: a fourth hardware platform (C8); an ablation with the modal notation unfolded for the LLMs (C10); an LLM at pass@512 on the residue (C11), for which the budget curve to pass@64 in \S\mref{sec:energy}\paper{} stands in; and McNemar tests as the significance test (C14), replaced by the clustered bootstrap and sign tests and reported only as the contrast. The runs added after the plan---longer budgets, the prompt ablation, the hybrid and the second family, and, on the M4 Max, the three Isabelle methods of Figure~\mref{fig:cost}\paper{} and LeanHammer (24--25 Nov)---are marked where they appear.

\subsection{Task sets}
The 294 theorems and 45 non-theorems exist in THF, \Lean{} and Isabelle/HOL, generated from one source; the identifier \texttt{Theory/Name} keys every result.
Ablation sets: the theorems with the earlier theorems of their theory as premises, in all three formats.
miniF2F-test served only to validate the LLM setup.
All task files were frozen and hashed before the runs; the second family (\S\mref{sec:benchmark}\paper{}) was built on 31 October by the same extraction, with its own positive and negative controls.

\subsection{Systems}
\begin{description}\small
\item[Higher-order ATPs, bundled with Isabelle 2025-2:] E 3.2.5 (Isabelle's schedule; \texttt{--auto}), Vampire 4.8 HO (default, CASC, HOL schedule), Zipperposition 2.1 (plain, portfolio), LEO-II 2.3.2 with E 3.2.5, Leo-III 1.8.1 (plain, with E 3.2.5), cvc5 1.2.0 on the SMT-LIB translation.
\item[Latest releases:] E 3.5.1, Vampire 5.1.0 (default, CASC), cvc5 1.4.2; LEO-II and Leo-III with E 3.5.1; LEO-II with Vampire 5.1.
\item[Partner search and reference versions:] LEO-II with the partner selected on a development split (E 3.3.3-ho, Table~\ref{tab:partners}); LEO-II 1.8.0 and Leo-III 1.7.18, the versions from before the provers' development on this benchmark.
\item[Soundness and countermodels (non-theorems):] the multi-core configurations of E, Vampire and Zipperposition; Nitpick; LEO-II; cvc5 in finite-model mode.
\item[Isabelle:] Sledgehammer with proof reconstruction and its default preplay limit of 5\,s (a find counts only if replayed within it; 60\,s in one run apart), on the THF problems through the TPTP import and in the native theories; \texttt{auto}, \texttt{blast}, \texttt{metis} and \texttt{smt} with the theory's axioms as chained facts; native Sledgehammer at 600\,s on the second family's 141 open tasks (25 Nov, \S\ref{sec:hybrid-family2}).
\item[Inside \Lean{} 4.33.1:] \texttt{grind}, \texttt{simp\_all}, \texttt{aesop}, \texttt{tauto}, each alone. LeanHammer without its premise selector on all 294 at 10 and 60\,s (25 Nov, \S\ref{sec:leanhammer}) and on the 45 non-theorems at 60\,s (26 Nov); the hybrid in \Lean{} with LeanHammer and the four tactics as step closers (5 Dec, \S\ref{sec:cascade-shares}); lean-auto and Duper alone were tried in a ten-task pilot and not run further.
\item[LLMs:] the eight models of Table~\ref{tab:models}, at pass@32 with their developers' recommended prompts and sampling, every attempt under the strict \Lean{} or Isabelle check.
\end{description}
\begin{table*}[t]
\centering\small
\begin{tabular}{@{}llrp{0.33\textwidth}l@{}}
\toprule
Model & Kind & Size & Sampling & Answer budget \\
\midrule
DeepSeek-Prover-V1.5-RL & prover & 7B & $T{=}1.0$, top-p 0.95 & 1,024 (context 4,096) \\
DeepSeek-Prover-V2-7B & prover & 7B & $T{=}1.0$, top-p 0.95 & 8,192 \\
Goedel-Prover-V2-8B / 32B & prover & 8B / 32B & $T{=}1.0$, top-p 0.95 & 32,768 \\
Pythagoras-Prover-4B / 32B & prover & 4B / 32B & $T{=}0.6$, top-k 20, top-p 0.95 & 32,768 \\
gpt-oss-120b & general & 120B (MoE) & $T{=}1.0$, top-p 1.0 (the developers' default) & 32,768 \\
Qwen3-235B-A22B-Thinking & general & 235B (MoE) & $T{=}0.6$, top-k 20, top-p 0.95 & 32,768 \\
\bottomrule
\end{tabular}
\caption{The models, their kind, size, sampling and answer budget, as run (seed 2026; vLLM, bf16, gpt-oss in MXFP4 and Qwen3 in FP8).}
\label{tab:models}
\end{table*}
Closed models available only through paid APIs were not included: their energy cannot be measured.

\subsection{Budgets, parallelism and platforms}
ATPs and Lean's automation got 10\,s and 60\,s per problem (Lean: of search, on top of its measured start-up); E, Vampire-HOL and Zipperposition also 600 and 3{,}600\,s on all problems, one core per problem, on the CPU cluster.
Single-core configurations ran 32 problems at a time on Helma, 8 on the M1 Pro and 12 on the M4 Max, multi-core configurations two at a time; Sledgehammer ran 16 problems at a time on Helma and one at a time on the Apple machines (Table~\ref{tab:platforms}).
Each LLM ran alone on an exclusive GPU node, the tasks split evenly over its instances (tensor-parallel 2 for the models up to 120B, 4 for Qwen3-235B), every attempt checked on Helma's CPUs with a limit of 120\,s.
The hybrid (C12) gave gpt-oss-120b 8 decomposition attempts per open theorem, and 32 in the runs reported apart, with 60\,s of Sledgehammer per intermediate lemma; the 8-attempt hybrid ran three times and the 20B decomposer twice (2 and 25 Nov, 4--5 Dec), the hybrid in \Lean{} once (5 Dec); gpt-oss-20b as a whole-proof prover on the 59 on Helma (6 Dec) and on the M4 Max (5--7 Dec). The ``first accepted attempt'' figures of \S\mref{sec:energy}\paper{} take each theorem's attempts in the order they were made and stop at the first the kernel accepts.

\begin{table*}[t]
\centering\small
\begin{tabular}{@{}p{0.16\textwidth}p{0.26\textwidth}p{0.50\textwidth}@{}}
\toprule
Platform & Hardware & Runs \\
\midrule
Reference node (Helma) & 2$\times$ AMD EPYC 9554, 4$\times$ NVIDIA H100 80\,GB & all systems, all task sets, ablations, three repetitions of the CPU suite, the Isabelle arm, the second family's LLM arm, the cascade stages \\
CPU cluster (Fritz) & 2$\times$ Intel Xeon Platinum 8360Y per node & the four budgets to an hour; Nitpick; pre-experiments of the Isabelle checker \\
Laptop (M1 Pro) & Apple M1 Pro, 16\,GB & all CPU systems; Sledgehammer in both settings; Isabelle's tactics; the second family's symbolic baselines; stage 1b of the cascade \\
Desktop (M4 Max) & Apple M4 Max, 128\,GB & all CPU systems; three LLM runs with MLX; miniF2F; the hybrid; stage 1b of the cascade; the long-budget runs on the S4 form of Th2; Sledgehammer in both settings and Isabelle's tactics (24 Nov); LeanHammer; the chained run of 25--26 Nov (Sledgehammer at 600\,s on the second family, the 8-attempt hybrid repeated, gpt-oss-20b as decomposer, LeanHammer on the non-theorems); the run of 4--5 Dec (two further samples of the hybrid, the hybrid in \Lean{}); gpt-oss-20b as a prover on the 59 (5--7 Dec) \\
\bottomrule
\end{tabular}
\caption{Platforms and what ran on them. The plan had an A40 GPU server as a second LLM platform; it served only a preliminary run of V1.5, superseded by the H100 runs, and the Apple desktop took its role.}
\label{tab:platforms}
\end{table*}

\subsection{Energy}
Every job held its node exclusively and began and ended with an idle phase (10 and 5 minutes on Helma, 10 and 10 on the Apple machines).
Host energy was read from the RAPL counters of both sockets in 10\,s windows (\texttt{likwid-powermeter}; package, and memory where the processor exposes it), GPU power and the GPUs' own energy counters every second, clocks and utilisation with them; the Apple machines used \texttt{powermetrics} (CPU, GPU and neural engine, every second).
Energy was attributed to single runs by their start, end and CPU time, and to LLM attempts by generated tokens.
We report \emph{marginal} energy (idle subtracted) throughout and give the \emph{gross} figure (as Helma is billed) for the cheapest model in \S\mref{sec:energy}\paper{}; the planned conversion to CO$_2$, data-centre overhead and GPU-hours was not pursued, as it would add assumptions but no measurement.

\subsection{Records}
Each prover or tactic run recorded problem, system, version, configuration, budget, verdict, start and end time, CPU time, peak memory, exit status and the full output.
Each LLM attempt recorded model and revision, prompt style, sampling parameters, prompt, reasoning and code tokens, generation and check times, the extracted proof, the full output and the verdict with its error class; the archive keeps the verdict fields of every attempt and the full output of the complete runs.
Each job recorded hardware, drivers, software versions, hashes of all binaries, models and task files, its phases and its energy time series.
The exact invocation of every configuration (command line with all options, partner provers and their options, binary hashes and version strings; for the LLMs the engine and sampling settings) was written by the runs themselves.

\subsection{Validation before the runs}
\begin{enumerate}\small
\item \emph{Freeze} of all binaries, environments, model revisions, task files and scripts (17 October; the runner's hash is part of the frozen manifest).
\item \emph{Preflight} of every configuration on every platform against known answers. Each ATP configuration had to prove again a set of problems it had proved quickly before and to claim nothing on the non-theorems; partner provers had to be called; no errors or unknown options were allowed; limits and process clean-up had to hold under parallel load; Lean's controls and the \Lean{} 4.9 environment had to pass their positive and negative controls.
\item \emph{Dry run} of the whole protocol on every platform on a small problem set, from which the analysis script had to produce every table and figure.
\end{enumerate}
The Isabelle checker, added after the freeze for the Isabelle arm, went through the same controls (negative controls rejected, positive controls passed) before its runs.

\subsection{Analyses}
pass@$k$ with the unbiased estimator; bootstrap intervals and sign tests over the 73 statements, which the 294 theorems instantiate; an error taxonomy of all rejected LLM attempts; a contamination check (publication dates against training cut-offs, similarity of generated to original proofs); energy to the first successful attempt; the token counts of accepted attempts. The planned analysis of problem features against success was not pursued.
Runs made before the protocol was fixed (the 40-task pilot on the M1 Pro) are reported as preliminary runs only.

\section{Further Results}\label{app:results}

Every figure of this section and Tables~\ref{tab:partners} and \ref{tab:vampire} are generated from the archived runs by \texttt{suite/reproduce.py}; the coverage tables are compiled from the same runs and every number in them is guarded by \texttt{suite/check\_claims.py}.

\begin{figure}[t]
\centering
\includegraphics[width=\figw]{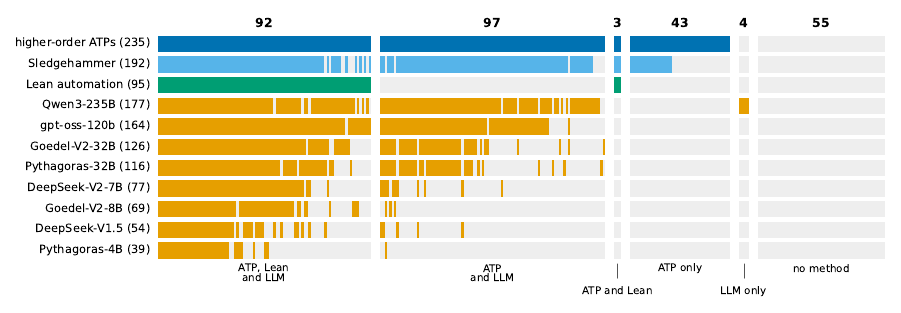}
\caption{First family. Who proves which of the 294 theorems: one column per theorem, coloured where a method proves it (ATPs: any sound configuration on any machine, 10 or 60\,s; Sledgehammer: 10 or 60\,s on the THF problems, definitions unfolded; Lean automation: any of the four tactics; LLMs: pass@32; native Sledgehammer, the hybrid and the Isabelle arm are not drawn), grouped by which combination of methods proves the theorem. The 294 columns are 73 statements over 26 theories, and a statement one method finds easy recurs in up to 20 columns, which is why methods are compared by resampling the statements and not the columns. The group at the right, proved by an LLM and by none of the methods drawn, is four columns of one statement.}
\label{fig:overlap}
\end{figure}

\begin{table*}[t]
\centering
\footnotesize
\setlength{\tabcolsep}{2.8pt}
\begin{tabular}{@{}ll rr rr rr c@{}}
\toprule
& & \multicolumn{2}{c}{Helma} & \multicolumn{2}{c}{M1 Pro} & \multicolumn{2}{c}{M4 Max} & Non-theorems \\
\cmidrule(lr){3-4}\cmidrule(lr){5-6}\cmidrule(lr){7-8}\cmidrule(l){9-9}
System & version(s) & 10\,s & 60\,s & 10\,s & 60\,s & 10\,s & 60\,s & false / O10 / refuted \\
\midrule
\multicolumn{9}{@{}l}{\emph{Higher-order ATPs, Isabelle bundle}}\\
LEO-II, E partner            & 2.3.2; E 3.2.5     & 224 & \textbf{235} & 224 & \textbf{234} & 229 & \textbf{235} & 0 / 0 / 6 \\
E (Isabelle schedule)        & 3.2.5              & 218 & 220 & 217 & 220 & 218 & 221 & 0 / 0 / 0 \\
E (\texttt{--auto})          & 3.2.5              & 209 & 212 & 208 & 211 & 209 & 212 & 0 / 0 / 0 \\
Vampire, HOL schedule        & 4.8 HO             & 217 & 217 & 209 & 217 & 211 & 218 & 0 / 0 / 0 \\
Vampire, CASC schedule       & 4.8 HO             & 163 & 186 & 167 & 185 & 169 & 186 & 0 / 0 / 0 \\
Vampire, default             & 4.8 HO             & 173 & 174 & 173 & 174 & 173 & 175 & 0 / 0 / 0 \\
Vampire, all cores$^{a}$     & 4.8 HO             & (218) & (228) & (184) & (198) & (189) & (198) & \textbf{14} / 3 / 0 \\
Zipperposition, portfolio    & 2.1                & 213 & 215 & 211 & 215 & 214 & 215 & 0 / 0 / 0 \\
Zipperposition               & 2.1                & 101 & 109 & 101 & 109 & 101 & 109 & 0 / 0 / 0 \\
Leo-III, E partner           & 1.8.1; E 3.2.5     & 187 & 202 & 157 & 202 & 169 & 202 & 0 / 0 / 0 \\
Leo-III                      & 1.8.1              & 176 & 182 & 168 & 178 & 171 & 178 & 0 / 0 / 0 \\
cvc5 (SMT-LIB)               & 1.2.0              & 151 & 153 & 148 & 148 & 148 & 149 & 0 / 0 / 22$^{b}$ \\
\multicolumn{9}{@{}l}{\emph{Higher-order ATPs, latest releases}}\\
LEO-II, E partner            & 2.3.2; E 3.5.1     & 216 & 219 & 215 & 219 & 216 & 219 & 0 / 0 / 6 \\
LEO-II, Vampire partner      & 2.3.2; Vampire 5.1 & \textbf{227} & 230 & \textbf{230} & 230 & \textbf{231} & 231 & 0 / 0 / 6 \\
E (Isabelle schedule)        & 3.5.1              & 217 & 220 & 217 & 220 & 218 & 221 & 0 / 0 / 0 \\
E (\texttt{--auto})          & 3.5.1              & 198 & 198 & 198 & 198 & 198 & 199 & 0 / 0 / 0 \\
Vampire, CASC schedule       & 5.1.0              & 215 & 220 & 211 & 217 & 213 & 219 & 0 / 0 / 0 \\
Vampire, default             & 5.1.0              & 141 & 153 & 141 & 153 & 142 & 153 & 0 / 0 / 0 \\
Leo-III, E partner           & 1.8.1; E 3.5.1     & 187 & 202 & 156 & 202 & 171 & 202 & 0 / 0 / 0 \\
cvc5 (SMT-LIB)               & 1.4.2              & 149 & 149 & 149 & 149 & 149 & 149 & 0 / 0 / 22$^{b}$ \\
\emph{any ATP}$^{d}$          &                    & 234 & 235 & 233 & 235 & 233 & 235 & \\
\midrule
\multicolumn{9}{@{}l}{\emph{Inside \Lean{} and Isabelle (Helma; the Apple machines agree for Lean)}}\\
\texttt{aesop}/\texttt{tauto}/\texttt{simp\_all}/\texttt{grind} & Lean 4.33.1 & \multicolumn{6}{c}{82 / 46 / 35 / 33; together 95} & 0 / 0 / -- \\
Sledgehammer, on the THF problems & Isabelle 2025-2 & 180 & 191 & 211 & 215 & & 214 & 0 / 0 / -- \\
Sledgehammer, in the native theory$^{e}$ & Isabelle 2025-2 & 196 & 207 & 186 & 207 & & 228 & 0 / 0 / -- \\
\texttt{blast}/\texttt{metis}/\texttt{smt}, native$^{e}$ & Isabelle 2025-2 & & & 13 & 153 & & 178 & 0 / 0 / -- \\
\midrule
\multicolumn{9}{@{}l}{\emph{LLMs, pass@32 (Helma, H100); in parentheses: also accepted under Lean 4.9}}\\
DeepSeek-Prover-V1.5-RL      & 7B                 & \multicolumn{6}{c}{54 (55)} & 0 / 0 / -- \\
DeepSeek-Prover-V2           & 7B                 & \multicolumn{6}{c}{77 (77)} & 0 / 0 / -- \\
Goedel-Prover-V2             & 32B                & \multicolumn{6}{c}{126 (128)} & 0 / 0 / -- \\
gpt-oss                      & 120B (MoE)         & \multicolumn{6}{c}{164 (164)} & 0 / 0 / -- \\
Qwen3-235B-A22B-Thinking     & 235B (MoE)         & \multicolumn{6}{c}{\textbf{177} (181)} & 0 / 0 / -- \\
Pythagoras-Prover            & 32B                & \multicolumn{6}{c}{116 (117)} & 0 / 0 / -- \\
Goedel-Prover-V2             & 8B                 & \multicolumn{6}{c}{69 (69)} & 0 / 0 / -- \\
Pythagoras-Prover            & 4B                 & \multicolumn{6}{c}{39 (40)} & 0 / 0 / -- \\
gpt-oss, Isabelle/Isar$^{f}$ & 120B (MoE)         & \multicolumn{6}{c}{70} & 0 / 0 / -- \\
\emph{any LLM}               &                    & \multicolumn{6}{c}{193 (196)} & \\
\bottomrule
\end{tabular}
\caption{First family. Theorems proved out of 294, by system, version and machine (Helma: median of three runs; bold: best per column). \emph{Bundle}: the provers shipped with Isabelle 2025-2, as Sledgehammer calls them; \emph{latest}: the newest official releases. The THF evaluation that accompanied the formalisation~\protect\cite{BenzmullerLean26}, run with LEO-II 2.2 and Leo-III 1.7.0, reports 232 theorems for all its provers together, against 235 here. Last column, on the 45 non-theorems (Helma, 60\,s): \emph{Theorem} claims on the 35 refuted ones / proofs of the 10 formerly open ones (O10) / countermodels found. $^{a}$Excluded from all other counts: it claims proofs of refuted non-theorems (Helma 6 at 10\,s and 14 at 60\,s; Apple machines 0 and 5). $^{b}$cvc5 in finite-model mode. $^{d}$All configurations without a false claim, including the selected partners, reference versions and multi-core configurations of Table~\ref{tab:coverage-more}. LLM proofs count only after the kernel has checked them. $^{e}$In the native Isabelle theories on the M1 Pro (\texttt{isa\_baseline.py}, one job, 27--29 Oct): Sledgehammer as a user calls it, and \texttt{blast}, \texttt{metis} and \texttt{smt} with the theory's axioms as chained facts, the counterpart of \Lean{}'s four tactics; no claim on the 45 non-theorems; the M4 Max column is the run of 24 Nov (60\,s only, the tactics four at a time), again with no claim on a non-theorem. $^{f}$The same model on the Isabelle tasks, writing Isar that Isabelle checks (\texttt{isa\_verify.py}: no \texttt{sorry}, no new axioms, no search commands, no oracle); pass@32 on Helma.}
\label{tab:coverage}
\end{table*}

\begin{table*}[t]
\centering
\footnotesize
\setlength{\tabcolsep}{2.8pt}
\begin{tabular}{@{}ll rr rr rr c@{}}
\toprule
& & \multicolumn{2}{c}{Helma} & \multicolumn{2}{c}{M1 Pro} & \multicolumn{2}{c}{M4 Max} & Non-theorems \\
\cmidrule(lr){3-4}\cmidrule(lr){5-6}\cmidrule(lr){7-8}\cmidrule(l){9-9}
System & version(s) & 10\,s & 60\,s & 10\,s & 60\,s & 10\,s & 60\,s & false / O10 / refuted \\
\midrule
\multicolumn{9}{@{}l}{\emph{Selected partners and reference versions}}\\
LEO-II, selected partner     & 2.3.2; E 3.3.3-ho  & 224 & \textbf{235} & 227 & \textbf{234} & 228 & \textbf{235} & 0 / 0 / 6 \\
LEO-II, reference            & 1.8.0; E 3.3.3-ho  & 156 & 176 & 154 & 171 & 156 & 175 & 0 / 0 / 6 \\
Leo-III, E partner           & 1.8.1; E 3.0.10-ho & 187 & 202 & 158 & 202 & 168 & 202 & 0 / 0 / 0 \\
Leo-III, ref., E partner     & 1.7.18; E 3.0.10-ho& 155 & 169 & 139 & 166 & 141 & 166 & 0 / 0 / 0 \\
Leo-III, reference           & 1.7.18             & 134 & 147 & 123 & 147 & 135 & 148 & 0 / 0 / 0 \\
\multicolumn{9}{@{}l}{\emph{Multi-core configurations (2 at a time)}}\\
E, all cores                 & 3.2.5 / 3.5.1      & 227 & 230 & 227 / 226 & 228 & 228 / 227 & 230 & 0 / 0--1$^{c}$ / 0 \\
Zipperposition, all cores    & 2.1                & 218 & 219 & 217 & 218 & 217 & 218 & 0 / 0 / 0 \\
Vampire HOL, all cores       & 4.8 HO             & 225 & 229 & 219 & 222 & 218 & 225 & 0 / 0 / 0 \\
Vampire, 5-core portfolio    & 4.8 HO             & 186 & 195 & 184 & 195 & 186 & 196 & 0 / 0--1 / 0 \\
Vampire, all cores           & 5.1.0              & 227 & 231 & 221 & 222 & 223 & 227 & 0 / 0 / 0 \\
\bottomrule
\end{tabular}
\caption{First family. Continuation of Table~\ref{tab:coverage}: the partner selected for LEO-II by the search on the development split (Table~\ref{tab:partners}), the reference versions from before the provers were developed further with this benchmark, and the multi-core configurations, 2 at a time (Helma: median of three runs). $^{c}$One O10 problem, uniqueness of essence in the actualist variant with Anderson's axioms, in 4 of 15 runs at 60\,s (Helma, M4 Max).}
\label{tab:coverage-more}
\end{table*}

\begin{figure}[h]
\centering
\includegraphics[width=\figw]{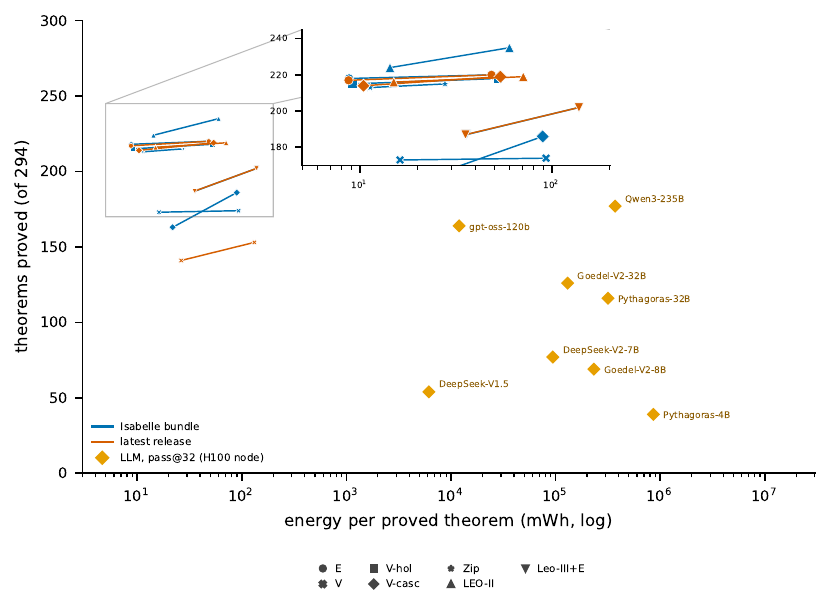}
\caption{First family. Coverage against energy per proved theorem, from the protocol runs: the provers on the CPU node (Helma, run~r1; package and memory, idle subtracted, apportioned by CPU time), the models on the H100 node (whole node, idle subtracted). Each line joins a prover's 10\,s and 60\,s point; colour: version set, marker: prover. The inset magnifies the prover cluster, where the whole field spans less than a factor of four. The models sit three to six orders of magnitude to the right.}
\label{fig:energy}
\end{figure}

\begin{figure}[h]
\centering
\includegraphics[width=\figw]{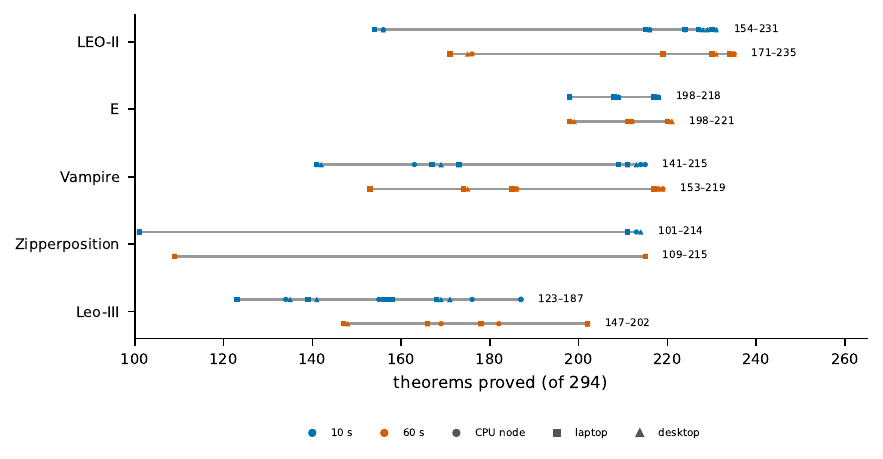}
\caption{Configuration sensitivity: theorems proved by each prover family across its configurations, versions and the three machines, at 10\,s and 60\,s, from the protocol runs; multi-core configurations are left out because ``all cores'' differs by an order of magnitude between the machines. The same binary can differ by 80 theorems depending on its mode.}
\label{fig:configrange}
\end{figure}

\begin{figure}[h]
\centering
\includegraphics[width=\figw]{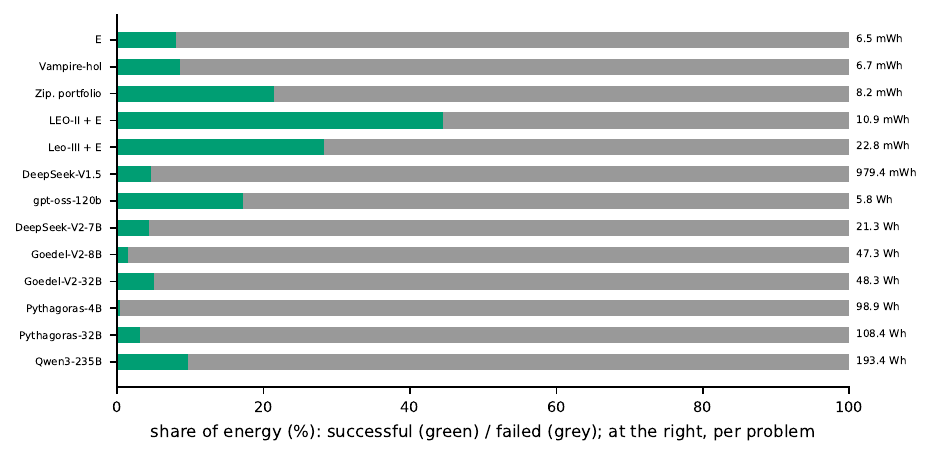}
\caption{First family. Where the energy goes: the share of each method's energy spent on attempts that fail (ATPs: Helma run~r1 at 10\,s, apportioned by CPU time; LLMs: the H100 runs at pass@32, apportioned by generated tokens). Each bar is normalised to the method's own energy; the absolute energy per problem is at the right. The provers waste a larger share and a negligible amount; the models waste a smaller share of a far larger amount.}
\label{fig:energysplit}
\end{figure}

\begin{figure}[h]
\centering
\includegraphics[width=\figw]{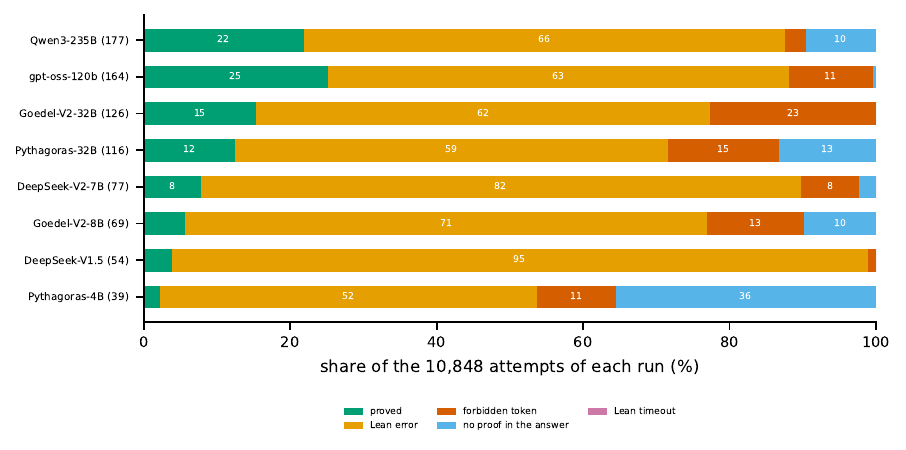}
\caption{First family. Outcome of the 10{,}848 attempts of each of the eight complete runs (294 theorems and 45 non-theorems, pass@32): proved, or the first reason the strict check rejected the attempt. The ranking by coverage is not the ranking by discipline: Pythagoras-4B leaves 36\,\% of its answers without an extractable proof at all, while DeepSeek-V1.5 almost always produces well-formed Lean that Lean then rejects. Most forbidden tokens are \texttt{sorry} or the word \emph{axiom} in a comment; without that filter one more theorem each passes for V2-7B and gpt-oss-120b.}
\label{fig:llmoutcomes}
\end{figure}

\begin{table}[t]
\centering
\footnotesize
\setlength{\tabcolsep}{1.2pt}
\begin{tabular}{@{}lrrrrr@{}}
\toprule
& & \multicolumn{3}{c}{on exactly those theorems} & \\
\cmidrule(lr){3-5}
Model & proved & model & E & LEO-II\,+\,E & ratio \\
 & & (Wh) & (mWh) & (mWh) & to E \\
\midrule
Pythagoras-Prover-4B      &  39 &  66.9 & 0.36$^{a}$ &  0.03      & 184\,k \\
DeepSeek-Prover-V1.5-RL   &  54 &   1.1 & 0.014      &  0.87      & 84\,k \\
Goedel-Prover-V2-8B       &  69 &  26.2 & 1.31$^{a}$ &  2.51      & 20\,k \\
DeepSeek-Prover-V2-7B     &  77 &  15.5 & 0.37$^{a}$ &  0.56      & 42\,k \\
Pythagoras-Prover-32B     & 116 &  55.6 & 3.97$^{a}$ & 11.5       & 14\,k \\
Goedel-Prover-V2-32B      & 126 &  25.8 & 4.97$^{a}$ & 13.0       & 5.2\,k \\
gpt-oss-120b              & 164 &   5.0 & 8.46$^{a}$ & 17.2       & \textbf{594} \\
Qwen3-235B                & 177 & 109.3 & 10.4$^{a}$ & 22.4$^{a}$ & 10\,k \\
\midrule
\multicolumn{2}{@{}l}{\emph{E, its own 220}}            & -- & 48.3 & --   & \\
\multicolumn{2}{@{}l}{\emph{LEO-II\,+\,E, its own 235}} & -- & --   & 60.1 & \\
\bottomrule
\end{tabular}
\caption{Matched energy: every method charged only for its work on exactly the set of theorems the model proved. LLMs: 32 attempts per theorem of that set, H100 node. Provers: 60\,s per problem, CPU node, run~r1, energy apportioned by CPU time, idle subtracted. E was never tuned on this family of theories and is the untainted comparator; LEO-II with its E partner is the strongest configuration here, but LEO-II was developed further on these very theories (\S\mref{sec:setup}\paper{}). $^{a}$the prover does not prove every theorem of that set and is charged for the rest at its time limit. The last two rows are the same provers over all the theorems they do prove, the denominator of Table~\mref{tab:energy}\paper{}; Figure~\mref{fig:matched}\paper{} draws this table. Ratios are computed from unrounded values.}
\label{tab:matched}
\end{table}

\begin{table}[h]
\centering\small
\begin{tabular}{@{}lrr@{}}\toprule
Partner & 10\,s & 60\,s \\\midrule
\multicolumn{3}{@{}l}{\emph{LEO-II 2.3.2} (40 candidates; selected: E-3.3.3-ho)}\\
\quad E-3.3.3-ho & 76 & 76 \\
\quad E-3.1.0-fo & 76 & 76 \\
\quad E-3.3.5-fo & 75 & 77 \\
\quad E-3.2.3-fo & 75 & 77 \\
\quad E-3.3.6-ho & 75 & 76 \\
\quad E-3.0.10-fo & 75 & 76 \\
\quad \dots & & \\
\quad Vampire-v4.8casc2023 & 55 & - \\
\quad E-3.0-ho & 54 & - \\
\quad E-2.2-fo & 37 & - \\
\multicolumn{3}{@{}l}{\emph{Leo-III 1.8.1} (44 candidates; selected: E-3.0.10-ho)}\\
\quad E-3.0.10-ho & 50 & 65 \\
\quad E-3.0.10-fo & 50 & 65 \\
\quad E-3.1.0-ho & 49 & 65 \\
\quad E-3.2.0-ho & 49 & 65 \\
\quad E-3.3.6-ho & 49 & 65 \\
\quad E-3.5.1-ho & 49 & - \\
\quad \dots & & \\
\quad E-3.2.3-ho & 38 & - \\
\quad E-2.2-fo & 37 & - \\
\quad Vampire-v4.8casc2023 & 34 & - \\
\bottomrule\end{tabular}

\caption{First family. Partner search on the development split (100 theorems; the six best and the three weakest candidates). The best E versions are within one theorem of each other; the rule fixed beforehand selects by 10\,s, then 60\,s, then total run time. No candidate claims a proof of a non-theorem.}
\label{tab:partners}
\end{table}

\begin{table}[h]
\centering\small
\begin{tabular}{@{}lrr@{}}\toprule
Vampire build & CASC call & no schedule \\\midrule
4.8 HO, CASC-2023 release (GitHub) & 0 & 9 \\
4.8 HO, Isabelle 2025-2 bundle & 0 & 9 \\
5.1.0 (latest release) & -- & 0 \\
\bottomrule\end{tabular}

\caption{First family. Proofs claimed for the 45 non-theorems (60\,s). \emph{CASC call}: portfolio with the higher-order schedule on 8 cores, as Vampire was run in CASC-29; \emph{no schedule}: portfolio on all cores without a schedule. Every such claim is false. The build from the CASC-29 competition source itself did not complete a run on Helma and is not shown.}
\label{tab:vampire}
\end{table}

\begin{figure}[h]
\centering
\includegraphics[width=\figw]{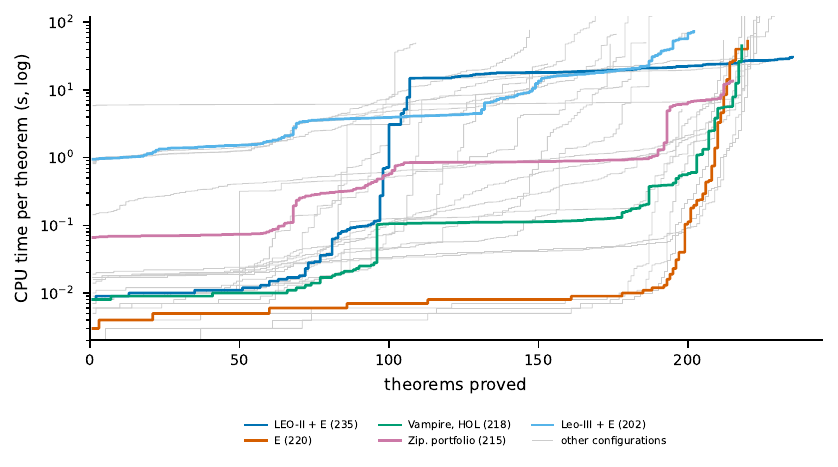}
\caption{First family. Cactus plot: for each prover, the number of theorems $x$ it proves within $t$ seconds of CPU time each, its runs sorted by time (Helma, run~r1 of the protocol, 60\,s budget); the five main configurations in colour, every other configuration grey. The shape is the prover's cost structure, and it differs from prover to prover. E settles 198 of its 220 theorems in under 0.1\,s of CPU each. LEO-II is bimodal: 92 of its 235 come just as fast, and the remaining 129 cost 10\,s or more, because its schedule of calls to E only starts once the cheap attempt has failed. Leo-III never answers in under 0.9\,s at all, its Java start-up being a floor under every proof it finds.}
\label{fig:cactus}
\end{figure}

\begin{figure}[h]
\centering
\includegraphics[width=\figw]{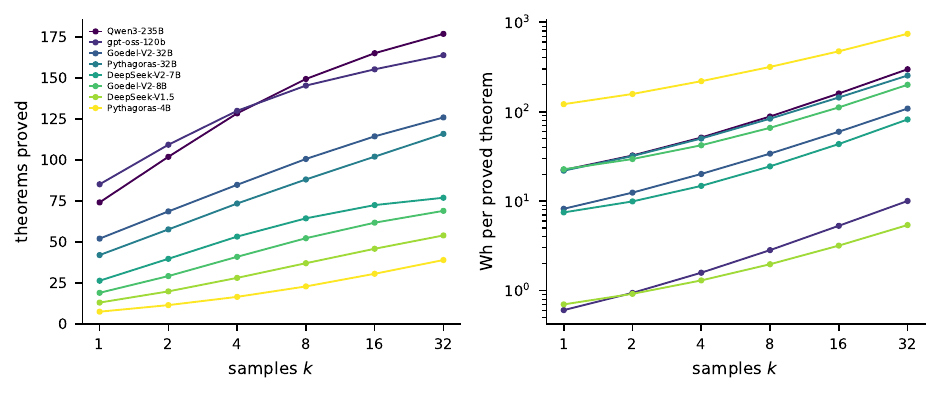}
\caption{First family. Left: theorems proved as a function of the number of samples $k$, for each of the eight models' complete runs on the H100 node (unbiased pass@$k$ estimator). Right: node energy per proved theorem over $k$, log scale. Every curve on the right rises: each further sample buys fewer proofs than the one before, so the cost of a proof grows with the budget that produced it.}
\label{fig:passk}
\end{figure}

\section{Details of the Experiments}\label{app:details}

This section holds the detail the body refers to: the full account of the second family, of the Sledgehammer settings and the Isabelle LLM arm, of Sledgehammer under budgets beyond the protocol's, of the repetitions and the hardware check, of the ablations on the Lean version, contamination and premises, of the energy measurements on the Apple machines, and of the cascade's stages on the residue.

\subsection{The second family in detail}\label{sec:family2}
The second family, introduced in \S\mref{sec:benchmark}\paper{}, is built from the Archive of Formal Proofs entry \emph{HOL\_in\_HOL\_Deep}, a deep embedding of higher-order logic in Isabelle/HOL with syntax, a calculus, a semantics, soundness and completeness. The extraction gives 288 tasks over ten theories, each with the context its original proof saw and nothing more, checked by the same rules as the first family (no \texttt{sorry}, no new axioms, no search commands, and the theorem must rest on no oracle). Replaying the entry's own proofs through the checker proves all 288, and eight negative controls -- \texttt{sorry}, \texttt{oops}, a new axiom, a search command, an oracle, a wrong proof, a forbidden word in a comment, and another theory's proof -- all fail, so the checker accepts what it should and nothing else.
Isabelle's own four tactics prove only 3 of the 288 at 60\,s (all trivial structural facts of the syntax), so the deep embedding is beyond them; Sledgehammer, the symbolic baseline, proves 147 of the 288 at 60\,s per task on the M1 Pro, 62.7\,Wh net for the whole family, 218\,mWh per task and 427\,mWh per proved theorem; a run of the same tasks a day earlier proved 148, which is the same nondeterminism the native setting shows on the first family. In 7 further tasks an ATP answered but Isabelle could not reconstruct the answer as a kernel proof; those count as failures here, which is the discipline the whole comparison rests on. Against the first family's 190\,mWh per problem and 260\,mWh per proof, the second costs the same per problem and more per proof, because it is harder: 51\,\% against 73\,\% coverage.
The LLM arm repeats the pattern of the first family on this unrelated domain: gpt-oss-120b, asked for Isabelle proofs under the same strict rule (pass@32, H100 node), proves 141 of the 288, across all ten theories and not only the easy ones---more than the tactics' 3, just below Sledgehammer's 147, and at 3.5\,kWh for the family it costs 25\,Wh per proved theorem against Sledgehammer's 0.4\,Wh, about sixty times as much for slightly less coverage. The symbolic side wins again, on energy as on count. A \Lean{} port of this family, so that the Lean-trained provers can meet it too, is future work; a feasibility port of its syntax theory (the locally nameless term core with ten of its structural lemmas, core Lean only, no \texttt{sorry}) is done.

\subsection{LeanHammer}\label{sec:leanhammer}
Lean's own hammer, LeanHammer~\cite{LeanHammer25}, runs without its premise selector, which the run did not set up and which is immaterial here, since the theories have no library and every premise, the theory's axioms, is already a hypothesis: the axioms are given as hypotheses, as for the four tactics, every premise count is set to 0 and the SMT part is off (\texttt{hammer\_baseline.py}; M4 Max, 25 Nov, four tasks at a time, with energy). It proves 116 of the 294 at 10\,s and the same 116 at 60\,s, for 20\,mWh per proved theorem: every failure is a goal left unsolved after about 7\,s, the hammer's own limits ending the search before either budget does. That is 27 theorems beyond the four tactics' 95 and 6 fewer, 122 together, and none of the 59 the ATPs leave open. Its local backends alone (Duper, lean-auto with Zipperposition) proved none of a ten-task pilot, as lean-auto's monomorphisation does not see through the embedding's type abbreviation. On the 45 non-theorems it claims none (26 Nov, 60\,s, 0.2\,Wh in all). Sledgehammer, the Isabelle hammer, remains the hammer that reaches the higher-order provers. What the \Lean{} side lacks is not configuration but a route from these goals to a higher-order prover and back: the goals quantify over predicates ($\forall^{\mathrm{m}} \varphi : e \to \sigma$), lean-auto's monomorphisation does not see through the embedding, and the tactics have no higher-order search; with the embedding's definitions unfolded or not, and without heartbeat limit, none of them proves Th1 of the second variant from the axioms (\S\ref{sec:cascade-shares}).

\subsection{Sledgehammer settings and the Isabelle LLM arm}\label{sec:sledgehammer}
Sledgehammer, which calls the same kind of provers from inside Isabelle, proves 191 at 60\,s on the THF problems with the embedding's definitions unfolded (192 over both budgets; only 59 if it has to rediscover the embedding from the definitions handed to it as facts), and 207 when called in the native Isabelle theory, where it sees the definitions and the library in context; the two settings are complementary, 229 together, and the native one proves three theorems that no ATP configuration proves (Th2 of the possibilist second variant, one of the four theorems of Section~\mref{sec:coverage}\paper{}, and inclusiveness of positiveness in the third variant, with and without Anderson's quantification). Called natively, Sledgehammer is not deterministic: a second 60\,s run proves 206 instead of 207 and a fourth theorem outside the ATP set (the possibilist-S4 form of that Th2), so the complementary set is four over the two runs. The THF setting depends on the machine more than the ATPs do: on the M1 Pro, one problem at a time with the whole laptop to Sledgehammer's parallel provers, it proves 211 at 10\,s and 215 at 60\,s (216 over both budgets, every one also proved by some ATP) against Helma's 180 and 191 with 16 problems sharing a node; the budget matters most at 10\,s, where the share of it the provers actually get decides.
Isabelle's own tactics \texttt{blast}, \texttt{metis} and \texttt{smt} prove 13 at 10\,s and 153 at 60\,s: a longer budget helps the tactics far more than it helps Sledgehammer, which gains 21.
Called natively on the Helma node (16 problems at a time, 11 Nov), Sledgehammer proves 196 at 10\,s and 207 at 60\,s and claims no non-theorem; its 207 share 183 theorems with the M1 Pro's 207 of 28 Oct and differ in 24 each way, the same nondeterminism across machines. Net energy on Helma: 32.9\,Wh at 10\,s and 81.2\,Wh at 60\,s for all 339 tasks (168 and 392\,mWh per proved theorem). On the 59 ATP-open theorems alone it proves 1 at 10\,s and 2 at 60\,s, the two PosIncl, for 6.0 and 18.2\,Wh.

The same gpt-oss-120b asked for Isabelle proofs, under the same strict rule (no \texttt{sorry}, no new axioms, no search commands such as Sledgehammer, which would hand the goal to the very provers it is compared with), proves 70: 61 of them it also proves in Lean, 9 only in Isabelle, 8 of which no Lean model proves. A quarter of its Isabelle answers re-declared the theory's axioms despite the instruction and were rejected unread. The strict rule is applied to the text of the answer before Isabelle sees it (no \texttt{sorry}, no \texttt{oops}, no new axiom, no search command, as listed in \S\mref{sec:benchmark}\paper{}), so a forbidden word inside an Isabelle comment also rejects the attempt, although a comment never reaches Isabelle; re-checking those 785 attempts with comments removed before the screen adds exactly one theorem, 71 instead of 70, as in \Lean{}, where the same relaxation adds one theorem each for V2-7B and gpt-oss-120b. The screening is therefore not what separates the two assistants.

\subsection{Sledgehammer with longer budgets}\label{sec:longbudgets}
\paragraph{The S4 form of Th2.}
After the runs above, one theorem remained beyond every symbolic method: Th2 of the second G\"odel variant in S4 (\texttt{GoedelVariantHOML2inS4/Th2}), proved by Qwen3-235B and by the hybrid. On the M4 Max (11 Nov, coverage only), native Sledgehammer proves it in six of six runs with a budget of 600 or 900\,s, after 226 to 328\,s each time, always with the same one-liner, \texttt{by (metis Ax2a Ax2b Ax3 Essence\_def[of G x] God\_def NecExist\_def[of x])}, which \texttt{metis} replays in 0.15 to 0.6\,s; with 300\,s the same proof is found twice at 288 and 303\,s but reported as unreconstructed, because the uninstantiated variant of the one-liner exceeds the 5\,s preplay limit. Isabelle's \texttt{auto}, \texttt{blast}, \texttt{metis} and \texttt{smt} with all facts time out at 600\,s. On the THF problem, eight ATP configurations time out at 3{,}600\,s (LEO-II with E 3.2.5, E 3.5.1 and Vampire 5.1; E 3.2.5 auto and E 3.5.1 auto-schedule; Vampire 4.8 and 5.1 CASC; Leo-III with E and a 24\,GB heap), Leo-III with the default 1\,GB heap runs out of memory after 132\,s, and the Fritz hour run of 1 Nov had E and Vampire-HOL time out and Zipperposition give up after 60\,s. The hard part is thus the selection and instantiation of six facts, not the proof, which is what the hybrid's two intermediate lemmas supply in three minutes (\S\mref{sec:cascade}\paper{}). With this, native Sledgehammer has reached all five forms of that Th2 across its runs, and no theorem of the benchmark is proved only by an LLM.

\paragraph{All 59 at 600\,s.}
On Helma (14 Nov, four problems at a time, RAPL), native Sledgehammer with 600\,s per problem proves 3 of the 59 theorems the ATPs leave open: the S4 form of Th2 after 495\,s and the two PosIncl after 201\,s each (the latter by \texttt{metis} from the axioms Ax2a, Ax2b and Th4 and the definition of God); it finds the proof of the possibilist-S4 form of the third variant's Th2 after 565\,s but cannot replay it within the preplay limit, and times out on the other 55. The phase takes 70 minutes and 232\,Wh net, 3.9\,Wh per problem and 77\,Wh per proved theorem. A first attempt with sixteen problems at a time (job 1320743) failed: 28 of the 59 Isabelle processes died within seconds on an SQLite error in Isabelle's export database and the rest reported time-outs long before 600\,s; four at a time, the same script ran without an error.

On the M1 Pro, one problem at a time (13--14 Nov), the same 600\,s prove 7 of the 59: Th2 of the second variant in its possibilist and possibilist-S4 forms, the two PosIncl, and Th2 of the third variant in its plain, S4 and possibilist forms, after 276 to 556\,s; the last three had been proved by no method before, so that outside the protocol's budgets 247 of the 294 theorems are proved and 47 by nothing we ran. Seven more proofs are found after 306 to 400\,s but not replayed within the 5\,s preplay limit: Th2 of the second variant in its plain, Anderson-quantified and S4 forms, the possibilist-S4 Th2 of the third variant, and Th3 of the second variant in its plain, Anderson-quantified and possibilist forms, the step from possible to necessary existence.

\paragraph{A longer preplay.}
Since half of the finds at 600\,s on the M1 Pro, and one of four on Helma, fail only at the 5\,s preplay limit, the run on Helma was repeated with a preplay limit of 60\,s (14 Nov, four at a time, RAPL; \texttt{isa\_baseline.py --preplay 60}, every other setting unchanged). It proves 4 of the 59, no find unreplayed and 55 time-outs: the two PosIncl as before, the S4 form of Th2, whose uninstantiated one-liner \texttt{metis} now replays in 151\,s, and the possibilist-S4 form of the third variant's Th2, found after 1{,}106\,s wall time with the instantiated one-liner that \texttt{metis} replays in 0.27\,s. With it, the last theorem only the hybrid had reached is reached by Sledgehammer as well. The phase takes 87 minutes and 251\,Wh net; the longer preplay costs little energy but lets a single call run far beyond its 600\,s budget, 1{,}450\,s for the S4 form, as every prover's find is replayed in turn. One problem at a time on the M1 Pro (14--15 Nov, 18.4 hours) the longer preplay proves 6 of the 59 and leaves no find unreplayed. It is not uniformly better than the protocol's 5\,s, however. Two theorems it proves are ones the 5\,s run only found: Th3 of the second variant in its Anderson-quantified form, the argument's own conclusion, after 1{,}309\,s of wall time, and the possibilist-S4 Th2 of the third variant after 1{,}210\,s. Three others that the 5\,s run proved time out here, because every find is now replayed for up to a minute and the replays are taken from the same wall-clock budget; of the seven finds the 5\,s run could not replay, two become proofs and five are not reached again. Over the two preplay settings 9 of the 59 are proved on the M1 Pro.
Counting every run at every budget, 248 of the 294 theorems are proved and 46 by nothing we ran, against 244 and 50 within the protocol; the four that the long budgets add are Th3 of the second variant Anderson-quantified and Th2 of the third variant in its plain, S4 and possibilist forms.

\paragraph{The two theorems only the hybrid proves.}
The same was tried on the two theorems only the hybrid certifies, Th2 of the third G\"odel variant in its Anderson-quantified and possibilist-S4 forms (M4 Max, 12 Nov, native Sledgehammer, 600\,s, three runs each). The Anderson-quantified form times out in all three runs. On the possibilist-S4 form Sledgehammer finds, after 387 to 389\,s each time, the uninstantiated one-liner \texttt{by (metis Ax2a Ax2b Ax3 Essence\_def God\_def NecExist\_def)}, the same shape as for the S4 form above, and reports it as unreconstructed because it exceeds the 5\,s preplay limit; the instantiated variant, which the S4 form yielded at 600\,s, did not appear here within 600\,s. With 1{,}200\,s (two runs each, 13 Nov) the Anderson-quantified form goes through, after 551 and 553\,s, with the same six-fact one-liner, which \texttt{metis} replays in 1.0 and 1.2\,s; the possibilist-S4 form again yields the one-liner, after 553 and 556\,s, and again it is not replayed within the 5\,s preplay limit. Within the budgets tried, one theorem of the benchmark thus remains the hybrid's alone, and for that one Sledgehammer finds a proof it cannot replay in time: the hybrid's two intermediate lemmas, closed by Sledgehammer in seconds each, supply in three minutes what the single search needs nine to twenty minutes for.

\subsection{Home versus away}\label{sec:homeaway}
\begin{figure}[t]
\centering
\includegraphics[width=\figw]{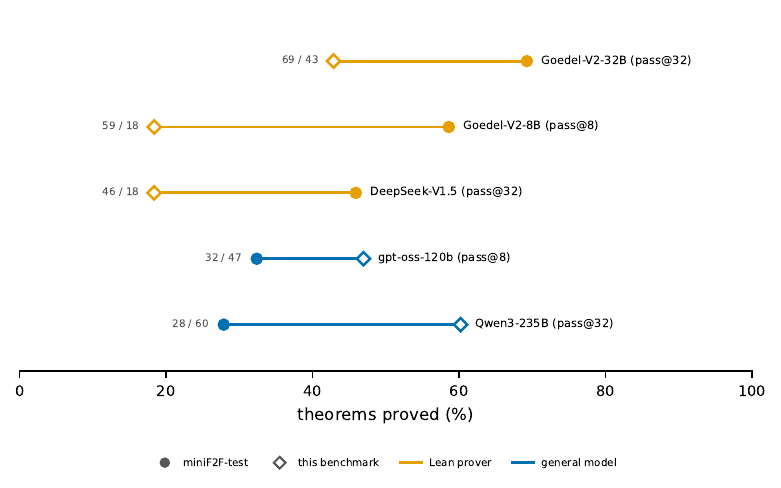}
\caption{First family. Home versus away: five models, each on the benchmark it was built for (miniF2F-test, 244 problems, circle) and on this one (294 theorems, diamond), at the same sample budget (pass@32, or pass@8 where marked); the numbers are miniF2F\,/\,ours in per cent. Specialised Lean provers in orange, general reasoning models in blue.}
\label{fig:homeaway}
\end{figure}

Five of the models run on both this benchmark and the one they were built for, miniF2F-test, at the same sample budget (Figure~\ref{fig:homeaway}): the three specialised Lean provers fall by 26 to 41 points on our tasks, the two general reasoning models rise by 15 and 32 points.

\subsection{Repetitions, machines, seeds and the prompt}\label{sec:hardware}
The three runs on Helma agree to within 2 theorems in every one of the 58 configuration--budget pairs (the 29 sound single-core configurations at 10 and 60\,s), in 45 of them exactly, and the 24 single-core configurations that ran on all three machines agree across them to within 5 theorems at 60\,s; the larger 10\,s differences are all prover start-up on a slower core (Table~\ref{tab:coverage}). Multi-core configurations are not comparable across machines by construction and are reported apart throughout. Energy was logged in all three runs, each a separate job on its own node of Helma; Table~\mref{tab:energy}\paper{} reports r1. Run r3 agrees with it to within 4.5\,\% per proved theorem over the 44 configuration--budget pairs with energy in both (median 1.6\,\%). Run r2 comes out at 46 to 81\,\% of r1: under load its node drew the same power (304 against 303\,W for E at 60\,s) but idled at 204\,W against 91\,W, and the idle subtraction removes that difference from every phase. The marginal figures thus depend on the baseline a node idles at; the gross ones, which \S\mref{sec:energy}\paper{} gives for the cheapest model, do not. Gross, the per-proof figures of the five provers of Table~\mref{tab:energy}\paper{} rise by factors of 1.2 to 1.5 at both budgets (run r1), those of the eight models by 1.2 to 1.5 as well, so the gap between the two kinds of system does not depend on the convention. Each check of an LLM attempt starts a \Lean{} process that imports the tactic modules, 5.9\,s of wall and 1.1\,s of CPU time on Helma (median of 640 runs) of a median check of 5 to 19\,s per model; a server holding the environment would spare it. At the 2.4\,W a busy core of Helma draws, the import is 7\,Wh over V1.5's 9{,}408 attempts, 2\,\% of that run's 332\,Wh, and 0.3\,\% of gpt-oss-120b's.

\paragraph{Hardware and seed.} To test whether the LLM results depend on the hardware, we repeat three runs on the M4 Max with MLX~\cite{MLX}, with the same prompts, budgets, sampling and check, 16 sequences generated at a time and each prompt prefilled once for all its attempts: V1.5 on all tasks with pass@32, gpt-oss-120b and Goedel-8B on all tasks with pass@8.
The LLM results do not depend on the hardware: on the M4 Max, V1.5 reproduces its 54 and gpt-oss-120b proves 138 at pass@8, all also proved on the H100s; Goedel-8B proves 54 at pass@8 against 69 at pass@32 (51 in common), and the failure mix matches to the point (71\,\% Lean errors, 13\,\% forbidden, 10\,\% no proof).

Nor do they depend on the seed. The full gpt-oss-120b run repeated on the H100 node with seed 2027 instead of 2026 (14 Nov, the same arguments otherwise) proves 162 theorems against 164, with 155 in common, 9 only in the first run and 7 only in the second, 171 over both; it accepts 2{,}693 of its 10{,}848 attempts against 2{,}727, costs 1{,}908\,Wh net on Helma against 1{,}960, and, like the first run, proves none of the 59 theorems the ATPs leave open. The sixteen theorems on which the two runs differ are all ones that an ATP proves in a hundredth of a second or less.

\paragraph{The prompt.}
Every model is prompted as its developers prescribe, with the task and nothing else, which is the weakest way to use it on a domain outside its training distribution; the obvious question is how much of the gap that accounts for. We therefore repeated the full gpt-oss-120b run with a briefing on the embedding appended to the prompt (14--15 Nov, H100 node, everything else unchanged): that a modal proposition is a predicate on possible worlds and $\lfloor\psi\rfloor$ its validity in all of them, that the connectives are ordinary functions on worlds, marked for Lean's simplifier (\texttt{@[simp]}), what the possibilist and actualist quantifiers mean, that the axioms of the theory are stated in the task and are available by name, and that proofs in this setting are short and direct and often term-mode. The briefing names no lemma, states no theorem and contains no proof of the benchmark; a check confirms it.
It changes almost nothing. The model proves 166 theorems instead of 164, accepts 2{,}823 of its 10{,}848 attempts instead of 2{,}727, and spends 1{,}880\,Wh instead of 1{,}960 (its answers are marginally shorter: a median of 3{,}852 generated tokens against 4{,}088). Of the two sets 156 theorems are common, 10 are proved only with the briefing and 8 only without; none of the 59 theorems the ATPs leave open falls either way, and the profile of the failures is unchanged (85.7\,\% a proof \Lean{} rejects against 84.1\,\%, 14.0\,\% a forbidden token against 15.3\,\%). Two theorems is the difference a change of random seed makes, and the two sets differ by as many statements.
The same briefing helps a specialised \Lean{} prover more, though not enough to change the picture. Goedel-Prover-V2-32B, the model furthest from this vocabulary of the three largest, proves 134 of the 294 with it against 126 without, 117 in common, 17 only with and 9 only without. It accepts fewer attempts with the briefing than without, 1{,}577 of 10{,}848 against 1{,}666, so the gain is not more successes but successes spread over more distinct theorems; it costs 18.0\,kWh against 16.4 and takes 10.9 hours against 9.4, the prompts being longer, and its failure profile is unchanged (73.9\,\% a proof \Lean{} rejects against 73.3\,\%). None of the 59 theorems the ATPs leave open falls to it either, and 134 remains below the 164 that gpt-oss-120b reaches without any briefing. The gap between the models and the provers is therefore not an artefact of how the models are asked.

\subsection{Differences that survive the clustering}\label{sec:separates}
The test of Section~\mref{sec:coverage}\paper{} resamples the 73 statements rather than the 294 theorems, because the forms of one statement rise and fall together. In full (\texttt{significance.py}): for a pair of systems the statistic is the difference in theorems proved; the interval is the 2.5th and 97.5th percentile of that difference over 10,000 draws of 73 statements with replacement, each draw taking every form of a drawn statement (seed 20261101); the sign test is the exact two-sided binomial over the statements on which the two systems differ in the number of forms proved, ties excluded; no correction for multiple comparisons is applied, the comparisons being the ones the protocol names, and the column-level McNemar test is reported only as the contrast. Beyond the comparisons reported there, two differences inside a kind of system do survive that resampling: Goedel-Prover-V2-32B over Pythagoras-Prover-32B (10 theorems, 95\,\% interval 3 to 19; 8 statements to 1) and the same gpt-oss-120b in \Lean{} over gpt-oss-120b in Isabelle/HOL (94 theorems, 48 to 152; 29 statements to 6). The finer rankings do not: Qwen3-235B's 13 theorems over gpt-oss-120b are an interval of $-7$ to 37 and a 7:7 split of the statements ($p = 1.0$), and Sledgehammer's 207 natively against 192 on the THF problems an interval of $-44$ to 18. For Qwen3-235B against gpt-oss-120b the column-level McNemar test counts 24 theorems one way and 11 the other, $p = 0.041$, where the clustered test over statements gives a 7:7 split: the columns are not independent, and the clustered test is the one we report.

\subsection{Lean version}\label{sec:drift}
The LLMs are not handicapped by a Lean newer than their training data. All 107,289 attempts of the eight model runs and the three premise ablations were re-checked under Lean~4.9 with Mathlib~v4.9.0, and 15,681 are accepted by both toolchains, 517 only by 4.9 and 16 only by 4.33. No run loses a theorem under the older toolchain and each gains 0 to 4 (Qwen3-235B 177 to 181, Goedel-Prover-V2-32B 126 to 128, Pythagoras-Prover-32B 116 to 117, V1.5 54 to 55, Pythagoras-Prover-4B 39 to 40; the parentheses in Table~\ref{tab:coverage}), the ranking is unchanged, and the union rises from 193 to 196 of 294. Under Lean~4.9 Qwen3-235B also adds the fifth form of the Th2 statement of Section~\mref{sec:coverage}\paper{}, the possibilist one in S4, and nothing else beyond the ATPs. The models' gap to the ATPs is therefore not an artefact of the Lean version.

\subsection{Contamination}\label{sec:contamination}
The models cannot have trained on these proofs, though nothing rules out earlier exposure to the argument and its ideas, which have been published since 2014~\cite{BenzmullerPaleoECAI14,LogiKEy20,BenzmullerScott25}. The Lean and THF formalisation tested here was released in September 2026~\cite{BenzmullerLean26}, after the training cut-off of every model, the latest of which (Pythagoras-Prover) is dated June 2026; the Isabelle/AFP entry appeared in February 2026 and the second family later still. The task hides the proof in any case: the model is given the axioms and the statement, never the original proof. And the generated proofs are independent of the published ones: over the 246 theorems the three fully-recorded models prove, the median similarity of an accepted proof to its original is 0.14, none is identical, and most are of a different kind entirely---a tactic proof where the source is a term, or the reverse (\texttt{contamination.py}). The direction of the bias settles it: contamination could only help a model that already had the answer, yet the models prove far less than the provers, so any leakage would only strengthen the conclusion.

\subsection{What the LLMs prove}\label{sec:llmprove}
The LLMs differ less in what they prove than in how often they succeed: the models differ by an order of magnitude in success per attempt, V1.5 is correct in 417 of its 9,408 attempts on the theorems, gpt-oss in 2,727; 4 to 19 of each model's theorems are proved by a single attempt out of 32.
The provers' strength largely overlaps Lean's own automation: V1.5 proves 5 theorems the four tactics miss and misses 46 they prove; gpt-oss, in contrast, proves 73 they miss and misses only 4, and Qwen3-235B proves 92 they miss and misses 10.
The profile separates the models more sharply than the coverage does: V1.5 fails above all by plausible tactics that do not close the goal (43\,\%), Pythagoras-Prover-4B by \Lean{} that does not parse (44\,\%), the two 32B provers by misusing the modal operators (53 and 56\,\%), and gpt-oss-120b mostly by leaving a goal open (45\,\%), that is, by proofs that are well-formed but incomplete (Figure~\ref{fig:llmoutcomes}).
The strict check rejects an attempt before \Lean{} sees it when its text contains a forbidden token: over the eight complete runs, 5{,}776 attempts for \texttt{sorry}, 3{,}060 for a new axiom, 283 for \texttt{admit}, 84 for \texttt{unsafe} and 17 for a word such as \texttt{countermodel}; none for \texttt{set\_option}, which the rule also bans and other evaluations allow, so the rule costs the models no proof that a heartbeat limit would have admitted. An early run without Mathlib's tactic modules settled how the protocol treats them: 15 of 16 failing V2-7B attempts used a tactic that exists only in Mathlib, so the modules are available in every run reported here. The outcome of every attempt of the eight complete runs, by the first reason the strict check rejected it, is Figure~\ref{fig:llmoutcomes}.

\subsection{Earlier theorems as premises: further numbers}\label{sec:premises}
With every theorem proved earlier in its theory given as an axiom, the original proofs pass in 292 of 294 cases. Sledgehammer rises from 192 to 232 at 60\,s and to 217 at 10\,s. Of the 59 theorems the ATPs miss without premises, gpt-oss proves 35 and Goedel-Prover-V2-32B 12 once given the earlier lemmas, all of them also proved by the ATPs with the same lemmas; with premises no LLM proves a theorem the ATPs miss. With the premises, gpt-oss-120b proves 238 of the 294, Goedel-Prover-V2-32B 159 and V1.5 42, against 164, 126 and 54 without; Lean's four tactics together prove 84 against 95.

\subsection{Energy on the Apple machines}\label{sec:apple}
Isabelle on the M1 Pro (M1 Pro): Sledgehammer in the native theory needs 130\,mWh per proved theorem at 10\,s and 331 at 60\,s (186 and 207 theorems; 8.2\,mWh of each is the start of an Isabelle process), the tactic sweep 422\,mWh at 60\,s for 153 -- three to eleven times \Lean{}'s automation per proof for 1.6 to 2.2 times its coverage, and still one to three orders of magnitude below the LLMs (5.4 to 743\,Wh per proof on Helma). On the THF problems the same laptop spends 106\,mWh per proved theorem at 10\,s and 260 at 60\,s (211 and 215 theorems; 7.5\,s and 8\,mWh of each is the start of an Isabelle process): roughly ten to forty times a single ATP, because Sledgehammer runs several provers at once and reconstructs the proof it gets back. Two reference points give that range: E and LEO-II measured on the same laptop in the 40-task pilot at 10\,s (2.75 and 4.30\,mWh per proof, so 25 to 38 times the 10\,s figure), and the five ATPs of the full suite on the M4 Max (4 to 12\,mWh per proof at 10\,s and 18 to 38\,mWh at 60\,s, so 9 to 25 times at 10\,s and 7 to 14 times at 60\,s).
The six-fold budget buys Sledgehammer 21 theorems at 2.1\,Wh each, sixteen times its 10\,s average: the extra time goes almost entirely to the 87 theorems that fail at either budget.
\paragraph{The same methods on the M4 Max.} The same three methods on the M4 Max (24 Nov, 60\,s; Sledgehammer one problem at a time, the tactics four): native Sledgehammer proves 228 for 414\,mWh per proved theorem, Sledgehammer on the THF problems 214 for 349\,mWh, and the tactic sweep 178 for 482\,mWh. The faster machine proves more (228 against 207, 178 against 153) and spends more per proof, its CPU drawing 16 to 25\,W under these loads against 12 to 17\,W on the M1 Pro; with this run Figure~\mref{fig:cost}\paper{} stands on one machine throughout.

\paragraph{Every method on the M4 Max.} On the M4 Max, where \texttt{powermetrics} measures CPU and GPU for every method alike (for the LLMs including Lean's check of each attempt), the picture is the same as on Helma (Figure~\mref{fig:cost}\paper{}): V1.5 spends 4.6\,Wh per proved theorem and gpt-oss-120b 5.2\,Wh (pass@8, all tasks), the bundle's five single-core ATPs 4 to 12\,mWh at 10\,s and 18 to 38\,mWh at 60\,s, Lean's four tactics 33\,mWh---factors of a few hundred to about a thousand. Goedel-Prover-V2-8B, whose attempts average 8,800 tokens and run to the 32,768-token limit in 13\,\% of cases, proves 54 of 294 there for about 61\,Wh per proof (3.3\,kWh for the 339 tasks, 9.7\,Wh per task, from the uninterrupted part of its run), one to fifteen thousand times the ATPs on the same machine.
The latest prover versions give the same picture (Figure~\ref{fig:energy}); Vampire 5.1's CASC schedule is the cheapest prover at 7.6\,mWh per proof.

\begin{figure}[t]
\centering
\includegraphics[width=\figw]{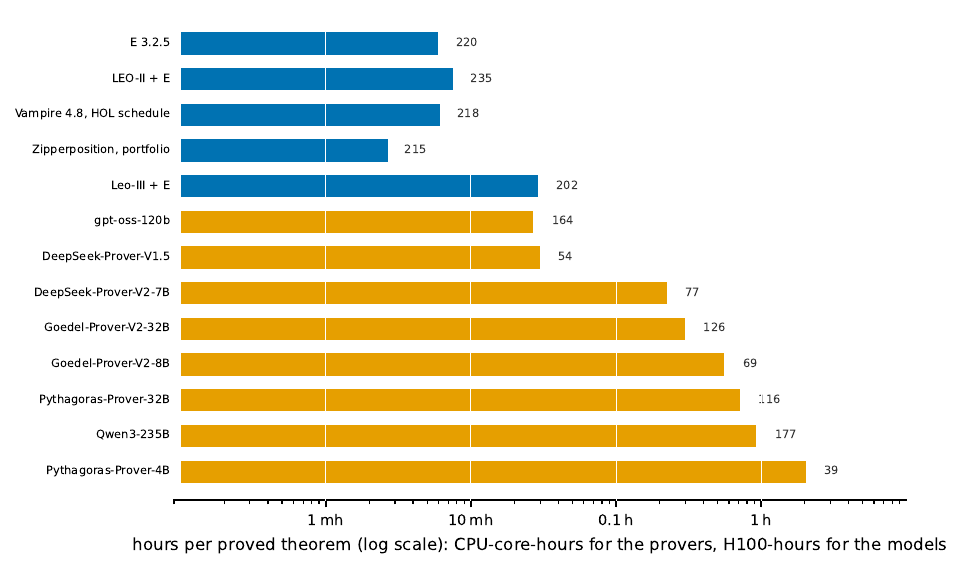}
\caption{First family. Compute time per proved theorem, the unit in which the literature prices proofs: CPU-core-hours for the five provers of Table~\mref{tab:energy}\paper{} at 60\,s on Helma (run~r1, CPU time over all 294 runs divided by the theorems proved), H100-hours for the eight models' complete pass@32 runs on Helma (four GPUs times the active hours, over the theorems proved). The number at each bar is theorems proved of 294.}
\label{fig:compute}
\end{figure}

\paragraph{The same comparison in compute time.}
Energy is what we measure, but the literature reports the cost of LLM proofs in money~\cite{Tsoukalas26}, which is bought in compute hours. Those are measured here too. On the H100 node a proved theorem costs the models between 0.03 H100-hours (gpt-oss-120b and V1.5) and 2.0 (Pythagoras-Prover-4B), with Qwen3-235B at 0.93; on the CPU node a proved theorem costs E 5.9 and LEO-II with its E partner 7.4 milli-core-hours, that is, about four seconds of one core wall-clock. At the on-demand prices of the usual providers, of the order of a few dollars per H100-hour and a few cents per core-hour, the ratio in money is of the same order as the ratio in energy. Figure~\ref{fig:compute} shows the same comparison method by method.
For V1.5 the energy of a single attempt (31 to 37\,mWh) is only 1.4 to 5 times one ATP run; for the reasoning models an attempt costs 0.2 to 3.5\,Wh, and a failed one more than a successful one, because a failed one usually runs to the token limit. Generation alone, GPU only, is 48\,\% of V1.5's net energy and 90\,\% of gpt-oss-120b's.

\subsection{The other direction: refutation}\label{sec:nitpick}
A prover can also settle a statement by refuting it, and no model in these experiments ever did. Isabelle's model finder Nitpick, run through the same TPTP interface, exhibits a countermodel for 35 of the 45 non-theorems within 30\,s each and for exactly the same 35 at 300\,s; the remaining ten are the formerly open problems, for which no countermodel can exist. On the 294 theorems it reports none, as it must. In the 193{,}808 LLM attempts recorded on these statements---the eight main runs, the Isabelle arm, the ablations and the repeated runs---no answer ever certified a statement false: a model can claim a proof and nothing else.

The models do not, however, recognise the false statements as false. Over the eight complete runs they spend 11{,}520 attempts on the 45 non-theorems, 32 per model and statement, exactly as on the theorems, and none is accepted. In 8{,}927 of them (77.5\,\%) the model produces a proof that \Lean{} rejects, in 1{,}363 (11.8\,\%) the answer contains a forbidden token, among them 930 uses of \texttt{sorry}, and in 1{,}230 (10.7\,\%) no proof can be extracted at all. The same three classes account for 77.9\,\%, 12.1\,\% and 10.0\,\% of the 65{,}045 failed attempts on the theorems: the models fail on a statement that cannot be proved in the same proportions, and by the same means, as on one that is merely hard. The distinction is made by the kernel. The first errors of the rejected attempts on the 45 non-theorems fall into the same classes as those on the theorems the models fail, every class to within one percentage point.

\subsection{Where the LLM stage of the cascade spends its energy}\label{sec:cascade-shares}
All 30 ATP configurations of Helma together leave 60 theorems open at 10\,s and 59 at 60\,s. The reason the LLM stage on those 59 costs twenty times the model's average per proof (read off the full run; forty times measured) is visible in the records: Qwen3-235B spends 37\,\% of its energy on the fifth of the benchmark the provers leave open, V1.5 17\,\% and gpt-oss-120b 20\,\%.
With native Sledgehammer in stage~1 (the M1 Pro closes 3 of the 59, Section~\mref{sec:cascade}\paper{}), 56 remain; read off the records of the runs on the 59, the hybrid certifies 6 of those 56, the two beyond every other method among them, for about 174\,Wh (its decomposition energy shared uniformly over the 59, its proving energy by step wall time), that is about 29\,Wh per theorem, and Qwen3-235B proves 3 of the 56 for about 23\,kWh, 7.7\,kWh per theorem. Measured on the 59 themselves (the main runs' arguments plus the list of the 59; pass@32, H100 node, 1,888 attempts each), gpt-oss-120b spends 363\,Wh and proves none, against the 388\,Wh read off its full run. Qwen3-235B spends 22.1\,kWh in 13.6\,h on Helma and proves two, Th2 of the possibilist second variant in S5 and in S4, each in 3 of 32 attempts; its full run had given 24.3\,kWh and four, with the two S4-free forms hit instead of the possibilist-S4 one. The LLM stage thus costs 11\,kWh per theorem measured and 6\,kWh read off the records. The remainder after stage~1 depends on the machine: native Sledgehammer closes 3 of the 59 on the M1 Pro, 5 on the M4 Max and 2 on the Helma node, so 54 to 57 remain.

\paragraph{The hybrid with 32 decomposition attempts.}
The hybrid of \S\mref{sec:cascade}\paper{} gives the LLM 8 decomposition attempts per theorem. It was repeated with 32 three times on the M4 Max: once for coverage alone (13--14 Nov, 30\,s per step, four steps at a time), which certified 10 of the 59, and twice with the energy sampler and the measured run's own settings (60\,s per step, six at a time), which certified 13 on 16--17 Nov and 12 on 18--19 Nov. The sampling is not reproducible across runs---the decompositions of two runs differ task by task under the same seed---so these are three samples of one configuration rather than three configurations.
The 12 of the last run are contained in the 13 of the first, and both contain the 10 of the coverage run and the 7 of the measured 8-attempt run; the one theorem that separates them is Th5 of the possibilist second variant. Six theorems come in beyond the 8-attempt run: Th2 of the third G\"odel variant in its plain, S4 and possibilist forms, which native Sledgehammer also reaches given 600\,s on the M1 Pro (\S\ref{sec:longbudgets}); Th3 of the possibilist second variant, for which the 600\,s search does find a proof but does not replay it; and Th5 of the possibilist second and third variants. Those last three no other run of this study proves at all, two of them in both measured runs and the third in one of the two; counting them, 251 of the 294 theorems are proved by something we ran and 43 by nothing. The decompositions have 2 to 5 intermediate lemmas, 39 for the 12 and 42 for the 13, a mean of 3.2; of the 47 tasks the last run does not certify, 37 fail at a step the provers do not close, 6 at the goal itself and 4 at the final kernel check. With 32 attempts the hybrid certifies all ten forms of Th2 of the second and third variants, the five of the second among the 59 and the five of the third.

\emph{Its energy.} We report the run of 18--19 November, which had the machine to itself (idle power 0.03\,W) and whose sampler covered all 19.0 hours of it: decomposition 39{,}129\,s at 48.9\,W of GPU and 3.9\,W of CPU power, \textbf{574\,Wh}; proving 28{,}141\,s at 40.1\,W, \textbf{313\,Wh}; \textbf{887\,Wh} in all and 74\,Wh per certified theorem, against 183\,Wh and 26\,Wh at eight attempts. Four times the attempts thus cost 4.9 times the energy, the decomposition stage alone 4.4 times, and the cost per certified theorem rises by a factor of 2.8.
The first of the two measured runs, on 16--17 November, is reported for its coverage only. Its CPU readings carry a load of the machine's own: 28.8\,W during the GPU-bound decomposition stage, varying between 1 and 43\,W over the hours, against 1.3\,W throughout the quiet 8-attempt run and 3.9\,W in the repetition, while the GPU power of that stage, 49.0\,W against 48.9\,W, matches the repetition to within a quarter of a percent. Its sampler, started with 43{,}200 points, also ran out after 13.5 of its 18.5 hours. Taking its GPU side from its own readings and the CPU share of each stage from the 8-attempt measurement gave 737\,Wh, which the repetition shows to be 20\,\% low: the proving stage draws 40.1\,W measured, where the 8-attempt run of the identical stage had given 25.7\,W. That stage is bounded by its 60\,s per step and not by throughput, so a machine under competing load finishes it in the same wall time while drawing less power---the likeliest reason the contaminated run reads low rather than high on the CPU side, and the reason the figures above are the quiet run's.

\paragraph{The 8-attempt hybrid repeated, and a smaller decomposer.}
The measured 8-attempt run was repeated on 25 Nov within the chained run of that day (M4 Max, machine to itself, idle 0.04\,W; decomposition 9{,}341\,s at 48.7\,W of GPU and 1.3\,W of CPU power, 130\,Wh; proving 8{,}634\,s at 24.9\,W, 60\,Wh; 189\,Wh in all). It certifies 10 of the 59, 19\,Wh per theorem: the 7 of the first run, Th2 of the third variant in its plain and S4 forms, and Th5 of its possibilist form, the set of the 32-attempt coverage run with Th5 in place of Th2 of the possibilist third variant. The energy of the two 8-attempt runs agrees to within 4\,\%, the coverage differs by three theorems: at eight attempts the sampling, not the budget, decides between 7 and 10. The same stage with gpt-oss-20b as the decomposer (same prompts, 8 attempts, 6{,}144 answer tokens) certifies 5 of the 59, the five forms of Th2 of the second variant, all among the 7 of the 120B run, and misses that run's two forms of Th2 of the third variant; 353 of its 472 attempts return no sketch at all (17 of 472 for the 120B model), and 52 of the 59 tasks get at least one. Its decomposition took 12{,}148\,s at 51.6\,W of GPU power, 177\,Wh, more than the larger model's 130\,Wh, since the small model spends its budget on reasoning that ends without a sketch; proving 10{,}797\,s at 14.4\,W, 43\,Wh; 220\,Wh in all, 44\,Wh per certified theorem. Both were run once more on 4--5 Dec (M4 Max, machine to itself; the idle baseline is the final idle phase, 0.04\,W, the first having carried a background task of the operating system in its minutes 1 to 5). The 8-attempt hybrid certifies 8 of the 59, the five forms of Th2 of the second variant and Th2 of the third in its plain, possibilist and possibilist-S4 forms, for 134 + 58 = 192\,Wh, 24\,Wh per theorem; over the three runs, 7, 10 and 8, six theorems are certified in every run and eleven in at least one. The 20B decomposer certifies 6, the five forms of Th2 of the second variant and Th2 of the third in S4, again 5 of the first run's 7, with 355 of its 472 attempts without a sketch, for 180 + 43 = 222\,Wh, 37\,Wh per theorem.

\paragraph{The hybrid in \Lean{} 4.}
To separate the role from the language, the hybrid was run in \Lean{} (5 Dec, M4 Max): the same prompt asks for the intermediate lemmas as \Lean{} \texttt{have} statements (\texttt{hybrid\_llm.py --family lean}; gpt-oss-120b, 8 attempts, 6{,}144 tokens), each step and the goal are closed by \Lean{}'s automation as the paper measures it, LeanHammer without premise selection and then \texttt{grind}, \texttt{aesop}, \texttt{simp\_all} and \texttt{tauto}, each followed by \texttt{done} so that a tactic that leaves the goal open falls through to the next, with 60\,s per call, and \Lean{}'s kernel certifies the whole file (\texttt{hybrid\_lean.py}). A self-test first: the four forms of Th2 of the second variant via the one lemma Th1, which the Isabelle hybrid certifies 4 of 4. In \Lean{} none of eight closers, the five above and three with the embedding's definitions unfolded and without heartbeat limit, proves Th1 from the axioms, so none proves Th2 from Th1: 0 of 4. On the 59, 457 of the 472 attempts carry a sketch, 4.0 steps on average, the first lemma of Th2 being Th1 word for word; the \Lean{} stage certifies 0 of 59 twice: with \Lean{}'s default heartbeat limit (5 Dec) 54 tasks fail at a step, 26 of them at the first, and 5 at the goal, in 29 minutes and 9\,Wh; without a heartbeat limit, the 60\,s of wall time per closer call the only bound (7 Dec), 51 fail at a step, 22 at the first, 5 at the goal and 3 exhaust the attempt's time, in 2.8 hours and 62\,Wh; the decomposition cost 109\,Wh. The model decomposes in \Lean{} as it does in Isabelle; what \Lean{} lacks is a closer of Sledgehammer's strength, and so the decomposer could be measured in Isabelle only.

\paragraph{The small model as a prover.}
The fourth cell of role against size, gpt-oss-20b proving whole in \Lean{} on the 59 at pass@32, was measured twice: on Helma (6 Dec, job 1562709, four instances of one H100 each, the arguments of the 120B run of 10 Nov otherwise) and on the M4 Max (5--7 Dec, MLX, the arguments of the gpt-oss runs of 24 Oct with 32 attempts). Both certify 0 of 59 in 1{,}888 attempts; the failures are 1{,}431 \Lean{} errors, 389 forbidden tokens and 68 answers without a proof on the M4 Max. The small model writes 28.1 million tokens on Helma and 26.5 million on the M4 Max, 14{,}900 and 14{,}000 per attempt with 27 and 24 attempts at the 32{,}768-token limit, against the 120B model's 7.4 million and 3{,}900 per attempt on the same 59. On Helma the run took 30 minutes and 782\,Wh net on the node (703\,Wh of GPU generation), 2.2 times the 120B model's 363\,Wh; on the M4 Max 36.7 hours and 1{,}965\,Wh net, the sampler covering 76\,\% of the phase before its 86{,}000-sample limit and the rest extrapolated at the sampled mean power of 53.6\,W, against 180\,Wh for its decompositions of the same 59 on the same machine. The table is thus complete, each role measured on one machine: as provers both models certify none of the 59 (363 and 782\,Wh on Helma); as decomposers the 120B model certifies 7 to 10 and the 20B model 5 to 6 (130 to 134 and 177 to 180\,Wh of decomposition on the M4 Max).

\subsection{The hybrid on the second family}\label{sec:hybrid-family2}
The cascade of \S\mref{sec:cascade}\paper{} is built on the first family, where the provers leave 59 theorems open and the whole-proof model reaches none of them. The second family inverts that starting point, which is what makes it the test of the arrangement: native Sledgehammer at 60\,s proves 147 of its 288 tasks and leaves 141 open, and of those 141 the whole-proof gpt-oss-120b proves 50 (pass@32 on the H100 node, 62\,\% of that run's generated tokens fall on these 141, so 2{,}185\,Wh of its 3.50\,kWh, 44\,Wh per task it proves).

\emph{Sledgehammer with ten minutes.} Whether the 141 are a matter of symbolic budget was tested on 25 Nov (M4 Max, four tasks at a time, 600\,s per task, machine to itself, with energy): native Sledgehammer proves 6 of the 141 (\texttt{Syntax/fvs\_defs}, \texttt{Syntax/pars\_defs}, \texttt{Syntax/cwff\_opn}, \texttt{Calculus/dneg}, \texttt{Soundness/Evar\_par}, \texttt{Completeness/tmord\_trans}), finds a proof for 8 more that it does not replay within the preplay limit, and times out on 127, in 7.2\,h and 301\,Wh, 2.1\,Wh per task and 50\,Wh per proved theorem, about what the whole-proof model pays per task it proves. Of the 50 tasks the model proves whole it reaches two, the two \texttt{Syntax} lemmas; of the two the hybrid certifies, neither.

The hybrid was run on exactly those 141 with the harness of the first family (\texttt{pilot/hybrid\_hih.py}: the scratch theory imports what the task's theory imports and replays it up to the task, 16 of the 141 stand inside a locale, each step is closed by Sledgehammer in that context and the assembled Isar proof is certified as a whole), 8 decomposition attempts per task, 60\,s per step, six steps at a time, on the M4 Max with the machine to itself. Decomposition took 7.83 hours and 462\,Wh, proving 4.86 hours and 146\,Wh.

\emph{The result.} The kernel certifies \textbf{2 of the 141}, \texttt{Calculus/prn\_swp\_swp} through three intermediate lemmas and \texttt{Consistency/cD\_bool} through two. The whole-proof model proves both of them as well, so the decomposition adds \textbf{no task at all}, and 91 of the 141 are reached by neither. That is not a failure of the mechanism: Sledgehammer closes at least one proposed lemma in 85 of the 141 tasks and up to ten in one of them, and in 31 tasks it closes every lemma the model proposes and only the goal does not follow. Of the remaining failures, 104 end at a step the provers do not close, 2 at the final kernel check (the assembled theory did not process), and 2 statements carry several propositions, which one Isar proof cannot discharge, and are skipped by design.

\emph{Why.} The 31 tasks whose every lemma closes locate the limit in the shape of the hybrid rather than in the model: 22 of them are proved by induction in the development, and a flat list of \texttt{have} lemmas, each closed by one automatic call, cannot carry an induction. Of the 141 open tasks, 74 have an inductive published proof, and the failure mode falls on them: every lemma closes and the goal does not follow in 22 of the 74 inductive tasks (30\,\%) against 9 of the other 67 (13\,\%). Of the 59 open theorems of the first family, none has an inductive published proof. A hybrid that may propose an induction scheme, or supply its own tactic for a step, is the obvious extension and was not run.

\emph{A correction.} A first run of this stage, on 19 November, certified 0 of the 141, and the reason was notation, not proving: the model writes its lemmas in the form it sees rendered (\texttt{occ s \(\subseteq\) occ t} with the character) while Isabelle's inner lexer wants \verb|\<subseteq>|, so every step failed with \texttt{Inner lexical error} before any search began. Of 20 sampled first steps, 18 died that way. The harness now maps every symbol character back through \texttt{\$ISABELLE\_HOME/etc/symbols}, Isabelle's own table, and the same 20 first steps give 12 proofs, 6 time-outs and 2 genuine syntax errors of the model's own; the decomposition prompt asks for the ASCII form as well. The numbers above are from the repeated proving stage over the same decompositions, which did not have to be generated again.

\clearpage   
\bibliographystyle{named}
\bibliography{refs}

\begin{thebibliography}{}

\bibitem[\protect\citeauthoryear{Acharya \bgroup \em et al.\egroup
  }{2026}]{Veritas26}
Manish Acharya, Zhenyu Liao, Yueke Zhang, Kevin Leach, Yu~Huang, and Yifan
  Zhang.
\newblock {VERITAS}: Verifier-guided proof search for zero-shot formal theorem
  proving.
\newblock arXiv:2606.19399, 2026.

\bibitem[\protect\citeauthoryear{Alp{\"o}ge}{2026}]{Alpoge26}
Levent Alp{\"o}ge.
\newblock Remark accompanying a {Lean} formalisation of the {Riemann}
  {Hypothesis}.
\newblock Release note, \url{https://alpo.ge/remark.pdf}, 2026.
\newblock 20 November 2026; the library at
  \url{https://alpo.ge/lean.tar.gz.part01} to \texttt{part14}.

\bibitem[\protect\citeauthoryear{Barbosa \bgroup \em et al.\egroup
  }{2022}]{cvc5-22}
Haniel Barbosa, Clark~W. Barrett, Martin Brain, Gereon Kremer, Hanna Lachnitt,
  Makai Mann, Abdalrhman Mohamed, Mudathir Mohamed, Aina Niemetz, Andres
  N{\"o}tzli, Alex Ozdemir, Mathias Preiner, Andrew Reynolds, Ying Sheng,
  Cesare Tinelli, and Yoni Zohar.
\newblock cvc5: A versatile and industrial-strength {SMT} solver.
\newblock In {\em Tools and Algorithms for the Construction and Analysis of
  Systems, {TACAS} 2022}, volume 13243 of {\em Lecture Notes in Computer
  Science}, pages 415--442. Springer, 2022.

\bibitem[\protect\citeauthoryear{Bentkamp \bgroup \em et al.\egroup
  }{2021}]{Zipperposition21}
Alexander Bentkamp, Jasmin Blanchette, Sophie Tourret, Petar Vukmirovi{\'c},
  and Uwe Waldmann.
\newblock Superposition with lambdas.
\newblock {\em Journal of Automated Reasoning}, 65(7):893--940, 2021.

\bibitem[\protect\citeauthoryear{Benzm{\"u}ller and Kirchner}{2026}]{HiHAFP26}
Christoph Benzm{\"u}ller and Daniel Kirchner.
\newblock A deep embedding of {HOL} in {HOL}: Soundness, completeness,
  consistency.
\newblock {\em Archive of Formal Proofs}, August 2026.
\newblock \url{https://isa-afp.org/entries/HOL_in_HOL_Deep.html}, Formal proof
  development.

\bibitem[\protect\citeauthoryear{Benzm{\"u}ller and
  Scott}{2025a}]{BenzmullerScott25}
Christoph Benzm{\"u}ller and Dana~S. Scott.
\newblock Notes on {G\"odel's} and {Scott's} variants of the ontological
  argument.
\newblock {\em Monatshefte f{\"u}r Mathematik}, 208(4):569--611, 2025.

\bibitem[\protect\citeauthoryear{Benzm{\"u}ller and
  Scott}{2025b}]{BenzmullerScottAFP25}
Christoph Benzm{\"u}ller and Dana~S. Scott.
\newblock Notes on {G\"odel's} and {Scott's} variants of the ontological
  argument ({Isabelle/HOL} dataset).
\newblock Archive of Formal Proofs, 2025.

\bibitem[\protect\citeauthoryear{Benzm{\"u}ller and {Woltzenlogel
  Paleo}}{2014}]{BenzmullerPaleoECAI14}
Christoph Benzm{\"u}ller and Bruno {Woltzenlogel Paleo}.
\newblock Automating {G\"odel's} ontological proof of {God's} existence with
  higher-order automated theorem provers.
\newblock In {\em ECAI 2014}, Frontiers in Artificial Intelligence and
  Applications, pages 93--98. IOS Press, 2014.

\bibitem[\protect\citeauthoryear{Benzm{\"u}ller \bgroup \em et al.\egroup
  }{2008}]{LEOII08}
Christoph Benzm{\"u}ller, Lawrence~C. Paulson, Frank Theiss, and Arnaud
  Fietzke.
\newblock {LEO-II} -- a cooperative automatic theorem prover for classical
  higher-order logic (system description).
\newblock In {\em Automated Reasoning, IJCAR 2008}, volume 5195 of {\em LNCS},
  pages 162--170. Springer, 2008.

\bibitem[\protect\citeauthoryear{Benzm{\"u}ller \bgroup \em et al.\egroup
  }{2020}]{LogiKEy20}
Christoph Benzm{\"u}ller, Xavier Parent, and Leendert van~der Torre.
\newblock Designing normative theories for ethical and legal reasoning:
  {LogiKEy} framework, methodology, and tool support.
\newblock {\em Artificial Intelligence}, 287:103348, 2020.

\bibitem[\protect\citeauthoryear{Benzm{\"u}ller}{2025}]{BenzmullerCADE25}
Christoph Benzm{\"u}ller.
\newblock Faithful logic embeddings in {HOL} -- deep and shallow.
\newblock In {\em Automated Deduction -- {CADE-30}}, LNCS, pages 280--301.
  Springer, 2025.

\bibitem[\protect\citeauthoryear{Benzm{\"u}ller}{2026a}]{BenzmullerLean26}
Christoph Benzm{\"u}ller.
\newblock {G\"odel's} and {Scott's} variants of the ontological argument in
  {Lean 4} and {TPTP THF}.
\newblock arXiv:2609.26806, 2026.

\bibitem[\protect\citeauthoryear{Benzm{\"u}ller}{2026b}]{BenzmullerOpenQuestions26}
Christoph Benzm{\"u}ller.
\newblock Proofs without nominals: {G\"odel's} ontological argument, its
  shallow embedding, and the open questions of the {Monatshefte} notes.
\newblock arXiv:2609.36279, 2026.

\bibitem[\protect\citeauthoryear{First \bgroup \em et al.\egroup
  }{2023}]{Baldur23}
Emily First, Markus~N. Rabe, Talia Ringer, and Yuriy Brun.
\newblock Baldur: Whole-proof generation and repair with large language models.
\newblock In {\em Proceedings of the 31st {ACM} Joint European Software
  Engineering Conference and Symposium on the Foundations of Software
  Engineering, {ESEC/FSE} 2023}, pages 1229--1241. ACM, 2023.

\bibitem[\protect\citeauthoryear{Fitelson and Zalta}{2007}]{FitelsonZalta07}
Branden Fitelson and Edward~N. Zalta.
\newblock Steps toward a computational metaphysics.
\newblock {\em Journal of Philosophical Logic}, 36(2):227--247, 2007.

\bibitem[\protect\citeauthoryear{Hannun \bgroup \em et al.\egroup }{2023}]{MLX}
Awni Hannun, Jagrit Digani, Angelos Katharopoulos, and Ronan Collobert.
\newblock {MLX}: Efficient and flexible machine learning on {Apple} silicon.
\newblock \url{https://github.com/ml-explore/mlx}, 2023.

\bibitem[\protect\citeauthoryear{Jiang \bgroup \em et al.\egroup
  }{2022}]{Thor22}
Albert~Q. Jiang, Wenda Li, Szymon Tworkowski, Konrad Czechowski, Tomasz
  Odrzyg{\'o}{\'z}d{\'z}, Piotr Mi{\l}o{\'s}, Yuhuai Wu, and Mateja Jamnik.
\newblock Thor: Wielding hammers to integrate language models and automated
  theorem provers.
\newblock In {\em Advances in Neural Information Processing Systems 35 (NeurIPS
  2022)}, 2022.

\bibitem[\protect\citeauthoryear{Jiang \bgroup \em et al.\egroup
  }{2023}]{DSP23}
Albert~Q. Jiang, Sean Welleck, Jin~Peng Zhou, Timothee Lacroix, Jiacheng Liu,
  Wenda Li, Mateja Jamnik, Guillaume Lample, and Yuhuai Wu.
\newblock Draft, sketch, and prove: Guiding formal theorem provers with
  informal proofs.
\newblock In {\em International Conference on Learning Representations (ICLR
  2023)}, 2023.

\bibitem[\protect\citeauthoryear{Kirchner \bgroup \em et al.\egroup
  }{2019}]{KirchnerBenzmullerZalta19}
Daniel Kirchner, Christoph Benzm{\"u}ller, and Edward~N. Zalta.
\newblock Computer science and metaphysics: A cross-fertilization.
\newblock {\em Open Philosophy}, 2(1):230--251, 2019.

\bibitem[\protect\citeauthoryear{Kirchner}{2022}]{KirchnerAOT22}
Daniel Kirchner.
\newblock Abstract object theory.
\newblock {\em Archive of Formal Proofs}, November 2022.
\newblock \url{https://isa-afp.org/entries/AOT.html}, Formal proof development.

\bibitem[\protect\citeauthoryear{Kov{\'a}cs and Voronkov}{2013}]{Vampire13}
Laura Kov{\'a}cs and Andrei Voronkov.
\newblock First-order theorem proving and {Vampire}.
\newblock In {\em Computer Aided Verification, CAV 2013}, volume 8044 of {\em
  LNCS}, pages 1--35. Springer, 2013.

\bibitem[\protect\citeauthoryear{{Lean FRO} and {Mathlib
  Initiative}}{2026}]{LeanRH26}
{Lean FRO} and {Mathlib Initiative}.
\newblock {Lean} verification of the {Riemann} {Hypothesis}.
\newblock Blog post,
  \url{https://leanprover-community.github.io/blog/posts/riemann-hypothesis/},
  2026.
\newblock 21 November 2026.

\bibitem[\protect\citeauthoryear{Leang \bgroup \em et al.\egroup
  }{2026}]{PythagorasProver}
Joshua Ong~Jun Leang, Zheng Zhao, Mihaela~C{\u{a}}t{\u{a}}lina Stoian, Qiyuan
  Xu, Haonan Li, Wenda Li, Shay~B. Cohen, and Eleonora Giunchiglia.
\newblock {Pythagoras-Prover}: Advancing efficient formal proving via augmented
  {Lean} formalisation.
\newblock {\em arXiv preprint arXiv:2606.12594}, 2026.

\bibitem[\protect\citeauthoryear{Lin \bgroup \em et al.\egroup
  }{2026}]{GoedelProverV2}
Yong Lin, Shange Tang, Bohan Lyu, Ziran Yang, Jui-Hui Chung, Haoyu Zhao, Lai
  Jiang, Yihan Geng, Jiawei Ge, Jingruo Sun, Jiayun Wu, Jiri Gesi, Ximing Lu,
  David Acuna, Kaiyu Yang, Hongzhou Lin, Yejin Choi, Danqi Chen, Sanjeev Arora,
  and Chi Jin.
\newblock {Goedel-Prover-V2}: Scaling formal theorem proving with scaffolded
  data synthesis and self-correction.
\newblock In {\em International Conference on Learning Representations (ICLR
  2026)}, 2026.
\newblock arXiv:2508.03613.

\bibitem[\protect\citeauthoryear{McGinness and Baumgartner}{2025}]{McGinness25}
Lachlan McGinness and Peter Baumgartner.
\newblock Large language models imitate logical reasoning, but at what cost?
\newblock In {\em AI 2025: Advances in Artificial Intelligence, 38th
  Australasian Joint Conference on Artificial Intelligence}, Lecture Notes in
  Computer Science, pages 80--96. Springer, 2025.

\bibitem[\protect\citeauthoryear{Miku{\l}a \bgroup \em et al.\egroup
  }{2024}]{Magnushammer24}
Maciej Miku{\l}a, Szymon Tworkowski, Szymon Antoniak, Bartosz Piotrowski,
  Albert~Q. Jiang, Jin~Peng Zhou, Christian Szegedy, {\L}ukasz Kuci{\'n}ski,
  Piotr Mi{\l}o{\'s}, and Yuhuai Wu.
\newblock Magnushammer: A transformer-based approach to premise selection.
\newblock In {\em International Conference on Learning Representations (ICLR
  2024)}, 2024.

\bibitem[\protect\citeauthoryear{{OpenAI}}{2025}]{gptoss}
{OpenAI}.
\newblock {gpt-oss-120b} \& {gpt-oss-20b} model card.
\newblock arXiv:2508.10925, 2025.

\bibitem[\protect\citeauthoryear{{OpenAI}}{2026}]{OpenAIMath26}
{OpenAI}.
\newblock {openai/math}: mathematical manuscripts and proof artifacts produced
  by an internal {OpenAI} model (721 manuscripts, 373 families of results).
\newblock GitHub repository, \url{https://github.com/openai/math}, 2026.
\newblock released 6 October 2026.

\bibitem[\protect\citeauthoryear{Paulson and Blanchette}{2012}]{Sledgehammer10}
Lawrence~C. Paulson and Jasmin~Christian Blanchette.
\newblock Three years of experience with {Sledgehammer}, a practical link
  between automatic and interactive theorem provers.
\newblock In Geoff Sutcliffe, Stephan Schulz, and Eugenia Ternovska, editors,
  {\em IWIL 2010: The 8th International Workshop on the Implementation of
  Logics}, volume~2 of {\em EPiC Series in Computing}, pages 1--11. EasyChair,
  2012.

\bibitem[\protect\citeauthoryear{Pham \bgroup \em et al.\egroup
  }{2026}]{TheoremBench26}
QuocViet Pham, Elvir Karimov, Andrey Galichin, and Ivan Oseledets.
\newblock {TheoremBench}: Evaluating {LLMs} on theorem proving in formal
  mathematics.
\newblock arXiv:2606.09450, 2026.

\bibitem[\protect\citeauthoryear{Poiroux \bgroup \em et al.\egroup
  }{2025}]{RLMEval25}
Auguste Poiroux, Antoine Bosselut, and Viktor Kun{\v{c}}ak.
\newblock {RLMEval}: Evaluating research-level neural theorem proving.
\newblock In {\em Findings of the Association for Computational Linguistics:
  EMNLP 2025}, pages 10946--10957, 2025.

\bibitem[\protect\citeauthoryear{{Qwen Team}}{2025}]{Qwen3}
{Qwen Team}.
\newblock {Qwen3} technical report.
\newblock {\em arXiv preprint arXiv:2505.09388}, 2025.

\bibitem[\protect\citeauthoryear{Ren \bgroup \em et al.\egroup
  }{2025}]{DeepSeekProverV2}
Z.~Z. Ren, Zhihong Shao, Junxiao Song, Huajian Xin, Haocheng Wang, Wanjia Zhao,
  Liyue Zhang, Zhe Fu, Qihao Zhu, Dejian Yang, Z.~F. Wu, Zhibin Gou, Shirong
  Ma, Hongxuan Tang, Yuxuan Liu, Wenjun Gao, Daya Guo, and Chong Ruan.
\newblock {DeepSeek-Prover-V2}: Advancing formal mathematical reasoning via
  reinforcement learning for subgoal decomposition.
\newblock arXiv:2504.21801, 2025.

\bibitem[\protect\citeauthoryear{Schulz \bgroup \em et al.\egroup }{2019}]{E19}
Stephan Schulz, Simon Cruanes, and Petar Vukmirovi{\'c}.
\newblock Faster, higher, stronger: {E} 2.3.
\newblock In {\em Automated Deduction -- {CADE} 27}, volume 11716 of {\em
  LNCS}, pages 495--507. Springer, 2019.

\bibitem[\protect\citeauthoryear{Schwartz \bgroup \em et al.\egroup
  }{2020}]{GreenAI20}
Roy Schwartz, Jesse Dodge, Noah~A. Smith, and Oren Etzioni.
\newblock Green {AI}.
\newblock {\em Communications of the ACM}, 63(12):54--63, 2020.

\bibitem[\protect\citeauthoryear{Sobel}{2004}]{Sobel04}
Jordan~Howard Sobel.
\newblock {\em Logic and Theism: Arguments For and Against Beliefs in God}.
\newblock Cambridge University Press, Cambridge, 2004.

\bibitem[\protect\citeauthoryear{Steen and Benzm{\"u}ller}{2021}]{LeoIII21}
Alexander Steen and Christoph Benzm{\"u}ller.
\newblock Extensional higher-order paramodulation in {Leo-III}.
\newblock {\em Journal of Automated Reasoning}, 65(6):775--807, 2021.

\bibitem[\protect\citeauthoryear{Strubell \bgroup \em et al.\egroup
  }{2019}]{Strubell19}
Emma Strubell, Ananya Ganesh, and Andrew McCallum.
\newblock Energy and policy considerations for deep learning in {NLP}.
\newblock In {\em Proceedings of the 57th Annual Meeting of the Association for
  Computational Linguistics, ACL 2019}, pages 3645--3650. Association for
  Computational Linguistics, 2019.

\bibitem[\protect\citeauthoryear{Sutcliffe and
  Benzm{\"u}ller}{2010}]{SutcliffeBenzmuellerTHF10}
Geoff Sutcliffe and Christoph Benzm{\"u}ller.
\newblock Automated reasoning in higher-order logic using the {TPTP} {THF}
  infrastructure.
\newblock {\em Journal of Formalized Reasoning}, 3(1):1--27, 2010.

\bibitem[\protect\citeauthoryear{{The mathlib Community}}{2020}]{Mathlib20}
{The mathlib Community}.
\newblock The {Lean} mathematical library.
\newblock In {\em Certified Programs and Proofs, CPP 2020}, pages 367--381.
  ACM, 2020.

\bibitem[\protect\citeauthoryear{Tsoukalas \bgroup \em et al.\egroup
  }{2026}]{Tsoukalas26}
George Tsoukalas, Anton Kovsharov, Sergey Shirobokov, Anja Surina, Moritz
  Firsching, Gergely B{\'e}rczi, Francisco J.~R. Ruiz, Arun Suggala, Adam~Zsolt
  Wagner, Eric Wieser, Lei Yu, Aja Huang, Mikl{\'o}s~Z. Horv{\'a}th, Andrew
  Ferraiuolo, Henryk Michalewski, Edward Lockhart, Codrut Grosu, Thomas Hubert,
  Matej Balog, Pushmeet Kohli, and Swarat Chaudhuri.
\newblock Advancing mathematics research with {AI}-driven formal proof search.
\newblock arXiv:2605.22763, 2026.
\newblock v2, 8 June 2026.

\bibitem[\protect\citeauthoryear{Wang \bgroup \em et al.\egroup
  }{2025}]{Kimina25}
Haiming Wang, Mert Unsal, Xiaohan Lin, Mantas Baksys, Junqi Liu, Marco~Dos
  Santos, Flood Sung, Marina Vinyes, Zhenzhe Ying, Zekai Zhu, Jianqiao Lu,
  Hugues de~Saxc{\'e}, Bolton Bailey, Chendong Song, Chenjun Xiao, Dehao Zhang,
  Ebony Zhang, Frederick Pu, Han Zhu, Jiawei Liu, Jonas Bayer, Julien Michel,
  Longhui Yu, L{\'e}o Dreyfus-Schmidt, Lewis Tunstall, Luigi Pagani, Moreira
  Machado, Pauline Bourigault, Ran Wang, Stanislas Polu, Thibaut Barroyer,
  Wen-Ding Li, Yazhe Niu, Yann Fleureau, Yangyang Hu, Zhouliang Yu, Zihan Wang,
  Zhilin Yang, Zhengying Liu, and Jia Li.
\newblock {Kimina-Prover} preview: Towards large formal reasoning models with
  reinforcement learning.
\newblock arXiv:2504.11354, 2025.

\bibitem[\protect\citeauthoryear{Xin \bgroup \em et al.\egroup
  }{2025}]{DeepSeekProverV15}
Huajian Xin, Z.~Z. Ren, Junxiao Song, Zhihong Shao, Wanjia Zhao, Haocheng Wang,
  Bo~Liu, Liyue Zhang, Xuan Lu, Qiushi Du, Wenjun Gao, Haowei Zhang, Qihao Zhu,
  Dejian Yang, Zhibin Gou, Z.~F. Wu, Fuli Luo, and Chong Ruan.
\newblock {DeepSeek-Prover-V1.5}: Harnessing proof assistant feedback for
  reinforcement learning and {Monte-Carlo} tree search.
\newblock In {\em International Conference on Learning Representations (ICLR
  2025)}, 2025.
\newblock arXiv:2408.08152.

\bibitem[\protect\citeauthoryear{Xu \bgroup \em et al.\egroup
  }{2026a}]{NTP4VC26}
Qiyuan Xu, Xiaokun Luan, Renxi Wang, Joshua Ong~Jun Leang, Peixin Wang, Haonan
  Li, Wenda Li, and Conrad Watt.
\newblock Neural theorem proving for verification conditions: A real-world
  benchmark.
\newblock In {\em International Conference on Learning Representations (ICLR
  2026)}, 2026.
\newblock arXiv:2601.18944.

\bibitem[\protect\citeauthoryear{Xu \bgroup \em et al.\egroup
  }{2026b}]{Minilang26}
Qiyuan Xu, Renxi Wang, Peixin Wang, Haonan Li, and Conrad Watt.
\newblock A minimalist proof language for neural theorem proving over
  {Isabelle/HOL}.
\newblock {\em Proceedings of the ACM on Programming Languages}, 10(OOPSLA1),
  2026.

\bibitem[\protect\citeauthoryear{Zheng \bgroup \em et al.\egroup
  }{2022}]{miniF2F22}
Kunhao Zheng, Jesse~Michael Han, and Stanislas Polu.
\newblock {miniF2F}: a cross-system benchmark for formal olympiad-level
  mathematics.
\newblock In {\em International Conference on Learning Representations (ICLR
  2022)}, 2022.

\bibitem[\protect\citeauthoryear{Zhu \bgroup \em et al.\egroup
  }{2025}]{LeanHammer25}
Thomas Zhu, Joshua Clune, Jeremy Avigad, Albert~Qiaochu Jiang, and Sean
  Welleck.
\newblock Premise selection for a {Lean} hammer.
\newblock arXiv:2506.07477, 2025.

\end{thebibliography}

\end{document}